\documentclass[
 reprint,
 amsmath,
 prl,
 amssymb,
 aps,
 nofootinbib,
 nobalancelastpage,
 longbibliography,
 preprintnumbers,
]{revtex4-1}

\usepackage{dsdshorthand}
\usepackage[bottom]{footmisc}
\usepackage{dsfont}
\usepackage[usenames,dvipsnames]{xcolor}
\usepackage{dcolumn}
\usepackage{booktabs}
\usepackage{tikz}
\usepackage{MorrisIn,lettrine,Romantik}

\usepackage[hidelinks]{hyperref}

\begin{document}

\setlength{\skip\footins}{0.5cm}
\addtolength{\textheight}{0.155in}
\addtolength{\topmargin}{-0.06in}

\title{
Graviton scattering at finite radius in AdS/CFT 
}

\author{Alexandre Homrich}
\affiliation{Walter Burke Institute for Theoretical Physics, Caltech, Pasadena, CA 91125, USA}

\begin{abstract}

We compute the four-point correlator of stress tensors in planar $\mathcal{N} = 4$ SYM at finite 't Hooft coupling, 
dual to tree-level graviton scattering in type IIB string theory on $\text{AdS}_5\times \text{S}^5$ at finite $R_\text{AdS}/\ell_s$. Key is a formula for the structure constants of exchanged operators built entirely in terms of the Quantum Spectral Curve (QSC).
This formulation is valid analytically in spin. In particular, we obtain the energy-energy correlator in the stress-tensor state and the Pomeron residue governing high-energy graviton scattering at finite coupling. Inverting the Regge asymptotics from the t-channel allows us to estimate the contribution of heavy operators to the stress-tensor correlator. Combined with exact light operator data, we compute the correlator at generic spacelike configurations. 
Our results interpolate from weak to strong coupling expansions, and are compared against numerical bootstrap bounds. 
\end{abstract}

\preprint{CALT-TH 2026-040}

\maketitle

\setcounter{secnumdepth}{1}
\section{Introduction}

Being able to actually compute observables in strongly coupled quantum field theories is quite awesome. It allows us at once to place hard checks on new ideas, 
and to find hints of new phenomena hidden in the complicated dynamics. 
This is especially true in holographic systems, which serve as a seed to our understanding of quantum gravity.

A beautiful example of this is the computation of the exact spectrum of single-trace operators in planar $\mathcal{N}=4$ SYM at finite 't Hooft coupling through integrability \cite{Minahan:2002ve,Beisert:2005fw,Beisert:2005tm,Beisert:2006ez,Gromov:2009tv,Bombardelli:2009ns,Gromov:2009bc,Arutyunov:2009ur,Gromov:2009zb,Beisert:2010jr,Gromov:2013pga,Gromov:2014caa}.
At first seen as a major milestone in precision tests of the AdS/CFT correspondence, it has since also proven to be an invaluable tool to test and develop ideas in QFT and gravity, see \cite{Alday:2007hr,Alday:2010ku,Costa:2012cb,Basso:2013vsa,Harmark:2017yrv,Caron-Huot:2019vjl,Dixon:2019uzg,Kologlu:2019mfz,Korchemsky:2019nzm,Bercini:2020msp,Arkani-Hamed:2021iya,Caron-Huot:2022sdy,Homrich:2022cfq,Alday:2023mvu,Chester:2023ehi,Caron-Huot:2024tzr,Alday:2025pmg,Dempsey:2025yiv,Alday:2026cpk} for a number of examples.

The goal of this paper is to, at once, advance the planar $\mathcal{N}=4$ SYM integrability program and demonstrate that we have now reached a point where we can \textit{in practice} compute not only the spectrum of the theory, but also the string amplitudes (i.e. the correlators), at generic couplings and kinematics. Our main example will be the graviton four-point amplitude and associated observables.

The organization of this paper is as follows. In section \ref{sec:kinematics} we recall how the graviton amplitude can be reconstructed from single-trace data. Sections \ref{sec:qsc} and \ref{sec:norm} concern integrability. We show how the single-trace data can be completely obtained from the solutions of the so-called quantum spectral curve (QSC), in an efficient way\footnote{Generic structure constants take seconds to compute with several digits of precision at $g^2 = \lambda/16\pi^2 = 1$.}. Our main contribution is a new formula for the Gaudin norm in terms of the QSC solution.

In section \ref{sec:zeroes} we discuss some non-trivial tests of our formulas directly at finite coupling. In particular, in \cite{Homrich:2022cfq} we proposed certain decoupling zeroes in the analytic continuation of matrix elements of subleading Regge trajectories as an exact non-perturbative prediction in CFT. We check this prediction, which serves as a highly non-trivial test of the formalism.

In section \ref{sec:pomeron} we compute the coupling of the Pomeron to two gravitons, and compare with the weak and strong coupling predictions. Combined with the Regge intercept, this gives a complete description of the leading Regge-trajectory approximation to the Regge limit \cite{Brower:2006ea,Cornalba:2007fs,Costa:2012cb}. Couplings to subleading trajectories are equally easy to compute.

In section \ref{sec:average} we examine the $s$-channel Regge limit from the perspective of the $t$-channel OPE. Here, the $t$-channel OPE is reaching the boundary of its domain of convergence. Requiring the $t$-channel data to reproduce the Regge scaling allows us to estimate the smeared spectral density of operators of large conformal spin and twist.

In section \ref{sec:euclidean} we combine exact data for low-lying operators with the Pomeron averages to sharply determine the graviton four-point amplitude at generic spacelike configurations, both Euclidean and Lorentzian. We match perturbative gauge theory at weak coupling \cite{Gonzalez-Rey:1998wyj,Eden:1998hh,Eden:2000mv,Bianchi:2000hn,Drummond:2013nda,He:2026uuv} and the AdS Virasoro-Shapiro amplitude at strong coupling \cite{Goncalves:2014ffa,Binder:2019jwn,Chester:2020dja,Alday:2022xwz,Alday:2023mvu,Alday:2026ukh,Ekhammar:2026deo,Ekhammar:2026pxr}. At intermediate coupling, we are consistent with the bootstrap bounds of \cite{Caron-Huot:2024tzr}.

In section \ref{sec:eec} we compute the energy-energy correlator $\text{EEC}(z)$ in the stress-tensor state. We do so with the Froissart-Gribov formula of \cite{Dempsey:2025yiv}. We compute the contribution of the left cut via the light-ray OPE \cite{Hofman:2008ar,Kologlu:2019mfz,Chang:2020qpj}, which we can evaluate over many subleading trajectories. For the right cut, we reorganize the source-detector expansion, via analyticity in spin, into a new formula which sums Regge trajectories over \textit{all} positive integer spin values, including points where there are no local operators. We match weak and strong coupling, and pass through the bootstrap bounds of \cite{Dempsey:2025yiv}.

\section{Kinematics and Dynamics}
\label{sec:kinematics}
Perhaps the most fundamental observable in a holographic theory is the correlator of four stress-tensor operators, dual to the scattering of four graviton states. In $\mathcal{N}=4$ SYM, thanks to superconformal symmetry, this correlator can be computed \cite{Belitsky:2014zha}, for generic polarizations, in terms of 
the four-point correlator of the scalar superprimaries 
\begin{equation} 
    \mathcal{O}_{20'}(x,y) \propto \text{Tr}\left[\left( y \cdot \phi(x)\right)^2\right]
\end{equation}
where the normalization is fixed such that $\langle \mathcal{O}_{20'}(x_1,y_1)\,\mathcal{O}_{20'}(x_2,y_2)\rangle=\left({y_{12}^2}/{x_{12}^2}\right)^{2}$. The $\mathcal{O}_{20'}$ four-point function, in turn, 
depends on a single function of the cross-ratios,
\begin{multline}\label{eq:defH}
  G\equiv  \langle \mathcal{O}_{20'}\mathcal{O}_{20'}\mathcal{O}_{20'}\mathcal{O}_{20'}\rangle=\text{tree}+\left(\frac{y_{13}^2\,y_{24}^2}{x_{13}^2x_{24}^2}\right)^{2}\\
    \times\frac{(z-w)(z-\bar{w})(\bar z-w)(\bar z-\bar w)}{c}\,\mathcal{H}(z,\bar{z})\,,
\end{multline}
where $c = (N_c^2-1)/4$ is the central charge and $(z,\bar{z}), (w, \bar{w})$ are the usual cross-ratios in terms of $x_i$ and $y_i$ respectively.

In the OPE, $G$ receives contributions both from single- and double-trace operators. Remarkably, thanks to the conformal dispersion relation of \cite{Carmi:2019cub,Caron-Huot:2022sdy}, $\mathcal{H}$ can be reconstructed entirely from the non-trivial single-trace data,
\begin{equation}\label{eq:disp}
    \mathcal{H}(z,\bar{z})=\mathcal{H}_{\rm sugra}(z,\bar{z})+\sum_{O} C_O^2\,\mathcal{P}_{\Delta_O,S_O}(z,\bar{z})\,,
\end{equation}
where $\mathcal{P}_{\Delta,S}$ are the Polyakov-Regge blocks \cite{Caron-Huot:2020adz,Caron-Huot:2022sdy},
 $\mathcal{H}_{\rm sugra}$ captures the (protected) piece of the correlator that survives in the supergravity limit $\lambda \to \infty$ \cite{DHoker:1999kzh,Arutyunov:2000py}, and the remaining sum runs over single-trace operators in long (unprotected) supermultiplets \cite{Dolan:2001tt,Dolan:2002zh}, see appendix \ref{app:dispersion} for the complete formulas.

All the dynamics is encoded in the single-trace data $(\Delta_O, C_O)$, which are determined from integrability. As we now discuss, both can be entirely and efficiently computed from the quantum spectral curve.

\section{QSC and Data}
\label{sec:qsc}
Sections \ref{sec:qsc} and \ref{sec:norm} are quite technical and might be left for the Jedi on a first read \cite{Ekhammar:2026deo,Ekhammar:2026pxr}.

In short, the QSC is a system of functional equations for a set of 256 functions $\mathbf{P},\mathbf{Q}$, with prescribed analyticity and asymptotic properties, see \cite{Gromov:2013pga,Gromov:2014caa,Gromov:2017blm,Levkovich-Maslyuk:2019awk} for a collection of references. 

We describe solutions of the QSC analytically in spin. The reason is two-fold. First, complex-spin physics plays a crucial role in sections \ref{sec:zeroes}--\ref{sec:eec}.  
Second, we find that the norm of each operator is obtained by off-shell variations of the QSC that deform the spin and violate integer spin conditions.
Some solutions at integer spin correspond to local operators $\mathcal{O}$, and we point out what simplifies there. Away from local operator points, the solutions describe the Regge trajectories of local operators \cite{Alfimov:2014bwa,Gromov:2015wca}, which, for simplicity, we continue to denote as $\mathcal{O}$.

For our purposes, it is enough to understand the QSC as follows. 
To each operator $\mathcal{O}$ we associate four functions $\mathbf{P}_a(u)$ analytic in the plane minus a square-root cut $u \in (-2g,2g)$, with $g^2=\lambda/(16\pi^2)$. They can be parametrized in terms of the \textit{Zhukowsky} variables $x$
\begin{equation}\label{eq:P}
    \mathbf{P}_a(u)=\sum_{m\geq \tilde{M}_a}\frac{p_{a,m}}{(gx)^{m}}\,,\qquad x+\frac{1}{x}=\frac{u}{g}\,,
\end{equation}
so that the monodromy around the cut is implemented as $x \rightarrow 1/x$. We also normalize $\mathbf P_1\mathbf P_2\simeq u^{-\tilde M_1-\tilde M_2}$ and $ \mathbf P_3 \simeq u^{-\tilde{M}_3}$ at $u\to\infty$ for later convenience.

The constants $\tilde{M}_a$ control the asymptotics of $\mathbf{P}_a$ and are entirely fixed by the $R$-charges $(J_1,J_2,J_3)$ of the operator $\mathcal{O}$. In the $\mathcal{O}_{20'}$ correlator, only operators\footnote{In the QSC, we label each multiplet by its descendant with $R$-charges $(J_1,J_2,J_3)=(2,0,0)$, dimension $\Delta$ and spin $S$. The superprimary has dimension $\Delta-2$ and spin $S-2$.} with R-charges $(J_1,J_2,J_3) = (2,0,0)$ contribute, which fixes $\tilde{M}_a = (2,1,0,-1)$ \cite{Gromov:2014caa}.
For completeness, and because we will need it in section \ref{sec:zeroes}, we will consider general left-right symmetric operators\footnote{These are operators invariant under reflection of the $\mathfrak{psu}(2,2|4)$ Dynkin diagram in the `Beauty' grading \cite{Beisert:2003yb,Basso:2017khq}. Only these operators couple to
two half-BPS operators at weak coupling \cite{Basso:2017khq}, and we assume that this integrability-derived
selection rule survives wrapping. Our numerical results support
this assumption.}. Such operators have $J_3=0$ and $2\tilde{M}_a=(J_1+J_2+2,\,J_1-J_2,\,J_2-J_1+2,\,-J_1-J_2)$. 

From the $\mathbf{P}_a$ we can construct sixteen functions $Q_{a|i}(u)$, analytic in the upper half-plane, via
\begin{equation}\label{eq:Qai}
    Q_{a|i}(u-\tfrac{i}{2})=\left(\delta_a^b+\mathbf{P}_a(u)\,\mathbf{P}^b(u)\right)Q_{b|i}(u+\tfrac{i}{2})\,,
\end{equation}
where
 $\mathbf{P}^a=\chi^{ab}\mathbf{P}_b$ with $\chi^{ab}=(-1)^a\delta_{a,5-b}$, and then the four fundamental Q-functions $\mathbf{Q}_i$, through
\begin{equation}\label{eq:Qi}
    \mathbf{Q}_i(u)=-\mathbf{P}^a(u)\,Q_{a|i}(u+\tfrac{i}{2})\,.
\end{equation}
The conformal quantum numbers ($\Delta,S$) enter through the asymptotics $\mathbf{Q}_i\simeq B_i u^{\hat{M}_i-1}$ in the solution (\ref{eq:Qi}), with $2\hat{M}_i=(\Delta-S +2,\Delta+S,2-\Delta-S,S-\Delta)$.

The equations above can be solved for generic coefficients $p_{a,m}$. Physical operators are selected by the \emph{gluing conditions}, which are the monodromy equations $\mathbf{Q}\rightarrow \tilde{\mathbf{Q}}$ around the $u \in (-2g,2g)$ cut. The conditions are:
\begin{equation}\label{eq:gluing}
    \widetilde{\mathbf{Q}}^i=\omega^{ij}\,\mathbf{Q}_j\,,\qquad
    \omega^{ij}(u+i)=\omega^{ij}(u)\,,
\end{equation}
where $\mathbf{Q}^i=-\chi^{ij}\mathbf{Q}_j$ and $\omega^{ij}$ is antisymmetric. 

For left-right symmetric states $\omega^{14}=\omega^{23}$ and we are free to fix the normalizations $\chi^{ab}Q_{a|i}Q_{b|j}=\chi^{ij}$ which implies $\mathrm{Pf}\,\omega=1$, as well as
\begin{equation}
B_1B_2=\prod_{i,a=1}^{2}(\hat{M}_i-\tilde{M}_a)/\big((J_2+1)(1-S)\big),
\end{equation}  
which will simplify some of our formulas below.

The QSC solutions then behave at $u\to\pm\infty$ as \cite{Gromov:2014caa,Alfimov:2014bwa,Gromov:2015wca}
\begin{equation}\label{eq:omasym}
\begin{aligned}
    &\omega^{12}\to\omega^{12}_{\pm\infty}\,,\qquad \omega^{34}\to\omega^{34}_{\pm\infty}\,,\\
    &\omega^{13}\to\hat{\omega}^{13}_{\pm\infty}\,e^{2\pi|u|}+\omega^{13}_{\pm\infty}\,,
\end{aligned}
\end{equation}
with constants $\omega^{ij}_{\pm\infty}$ and $\hat{\omega}^{13}_{\pm\infty}$. The remaining components vanish, $ \omega^{14},\,\omega^{24}\to0\,$. For local operators, we have $\omega^{13} \to 0$.

At fixed $g$ and $S$, these equations fix at once the coefficients $p_{a,m}$, the constants in (\ref{eq:omasym}), and the dimension $\Delta$. In practice, these equations can be solved numerically \cite{Gromov:2015wca,Ekhammar:2024rfj}, and a number of very fast high-precision solvers are available \cite{Marboe:2014gma,Marboe:2018ugv,Gromov:2023hzc,qscgithub}.

Finally, contracting (\ref{eq:gluing}) with $Q_{a|i}(u+\tfrac{i}{2})$ we obtain
the same conditions in terms of $\mathbf{P}_a$,
\begin{equation}\label{eq:mu}
    \widetilde{\mathbf{P}}_a=\mu_{ab}\,\mathbf{P}^b\,,\quad
    \mu_{ab}=Q_{a|i}(u+\tfrac{i}{2})\,Q_{b|j}(u+\tfrac{i}{2})\,\omega^{ij}\,.
\end{equation}
We note that the monodromy equation (\ref{eq:mu}) itself can be thought of as the quantization condition, in place of (\ref{eq:gluing}). This is the form that we will use for the norm.

The QSC has been the state-of-the-art solver for the finite-coupling spectrum of $\mathcal{N} =4$ SYM for over a decade now \cite{Gromov:2013pga,Gromov:2014caa,Gromov:2015wca}. In a recent landmark result \cite{Basso:2022nny}, Basso, Georgoudis and Sueiro onboarded the QSC as a method to compute the structure constants of the theory. For two half-BPS operators and one left-right symmetric state (such as those contributing to $\mathcal{H}$), they conjecture
\begin{equation}
    C_O = \mathcal{N} \mathcal{A} \mathcal{B}_p
\end{equation}
where $2 p = p_1 + p_2$, with $p_1, p_2$ the R-charges of the half-BPS operators. In \cite{Basso:2022nny}, the authors build upon the hexagonalization framework \cite{Basso:2015zoa,Basso:2015eqa,Jiang:2016ulr,Eden:2016xvg,Fleury:2016ykk,Basso:2017khq,Basso:2017muf,Bargheer:2017nne,Fleury:2017eph,Giombi:2018qox,Bargheer:2018jvq,Coronado:2018ypq,Coronado:2018cxj,Kiryu:2018phb,Jiang:2019xdz,Jiang:2019zig,Komatsu:2020sup,Basso:2022nny,Bercini:2022jxo,Ferrando:2025qkr,Coronado:2025xwk}, which expresses the structure constant by cutting open the worldsheet pair of pants describing the three-point function along the seams. 

The factors $\mathcal{N}, \mathcal{A}$ and $\mathcal{B}_p$ have a natural interpretation in this framework. $\mathcal{A}$ corresponds to the contribution of the virtual particles resumming the pair of pants along the seams adjacent to the unprotected operator, while $\mathcal{B}_p$ resums the contribution from the seam connecting the two protected operators. $\mathcal{N}$ is the norm of the unprotected operator, and is the technical centerpiece of this work as we will soon discuss.

Another major contribution came from Ekhammar, Georgoudis and Gromov \cite{Ekhammar:2026sli} who expressed $\mathcal{B}_p$ as a determinant built out of the $\mathbf{Q}_i$, in the case of $(u \leftrightarrow -u)$ even states. Replacing their determinant by a Pfaffian \cite{Ekhammar:2026sli} and deforming the contour from the real line to above the cut $u\in(-2g,2g)$ extends their formula to any left-right symmetric state, including states that break $(u\leftrightarrow -u)$ symmetry:
\begin{align}
    \mathcal{B}_p&=\mathrm{Pf}_{m,n\geq 0}\left[\mathcal{M}_{mn}\right],\label{eq:Bp}\\
    \mathcal{M}_{mn}&=\tfrac{(-1)^m-(-1)^n}{4}+\int_{-2g}^{2g}\!\frac{du}{2\pi i g}\big[\Psi_m\widetilde{\Psi}_n-\Psi_n\widetilde{\Psi}_m\big],\notag
\end{align}
where $w_m=x^{-p-m}/(x-1/x)$ and
\begin{equation}\label{eq:Psi}
\begin{aligned}
    \Psi_m(u)&=w_m(u)-\mathbf{Q}^i(u)\sum_{a\geq 1}(w_m\mathbf{Q}_i)(u+ia)\,,\\
    \widetilde{\Psi}_m(u)&=\widetilde{w}_m(u)-\widetilde{\mathbf{Q}}^i(u)\sum_{a\geq 1}(w_m\mathbf{Q}_i)(u+ia)\,.
\end{aligned}
\end{equation}
For most states the sums in (\ref{eq:Psi}) diverge, and are defined by $\zeta$ regularization. 

The formula (\ref{eq:Bp}) can be easily evaluated from the QSC solution. We emphasize the key point: the Bethe roots describing the non-trivial operator in the hexagon framework have completely disappeared in this expression, which is entirely determined through QSC variables\footnote{This was already the case in the formulation of \cite{Basso:2022nny}.}.

Meanwhile, $\mathcal{A}$ is more complicated, see \cite{Basso:2022nny}.
 It depends non-trivially on the physical Bethe roots, and is expensive to compute for highly excited operators (it is also not analytic in spin). Another major contribution from Ekhammar, Georgoudis and Gromov was to note that, for the Konishi state,
\begin{equation}\label{eq:AfromB}
    \mathcal{A}^2=-\frac{\omega^{12}_{+\infty}}{\omega^{34}_{+\infty}}\,g^4\,\frac{\Gamma\left(\frac{\Delta+S}{2}\right)^2}{\Gamma\left(\frac{S-\Delta}{2}\right)^2}\,\mathcal{B}_2^2\,,
\end{equation}
where for Konishi $S=2$. Soon after, \cite{Lefundes:2026smg,Georgoudis:2026flq} extended the formula to the whole leading SL$(2)$ trajectory, adding the $S$ dependence in (\ref{eq:AfromB}). The rewriting (\ref{eq:AfromB}) is analytic in spin.

Here we add two contributions. First, we verify numerically for various states that the formula (\ref{eq:AfromB}) holds unchanged for left-right symmetric multiplets with an R-symmetry singlet superprimary. This includes all states contributing in (\ref{eq:disp}). Second, for left-right symmetric states whose superprimary carries non-trivial R-charge, we generalize (\ref{eq:AfromB}) to
\begin{equation}\label{eq:Ageneral}
    \mathcal{A}^2=-\frac{\omega^{12}_{+\infty}}{\omega^{34}_{+\infty}}\left[\frac{g^{J_1}\,\Gamma(\hat{M}_2-\epsilon)\,\mathrm{Pf}'\,\widehat{\mathcal{M}}}{\Gamma(1-\hat{M}_1+\epsilon)\prod_{a=1}^{2}\Gamma(\tilde{M}_a-\epsilon)}\right]^2,
\end{equation}
where $\epsilon=|p_1-p_2|/2$. In (\ref{eq:Ageneral}), $\widehat{\mathcal{M}}$ is the matrix $\mathcal{M}$ in (\ref{eq:Bp}) at
$p=\epsilon$, and $\mathrm{Pf}'$ is its Pfaffian with rows and columns
$\tilde{M}_1-1-\epsilon$ and $\tilde{M}_2-1-\epsilon$ removed.

Crucially, (\ref{eq:AfromB}) and (\ref{eq:Ageneral}) depend entirely on QSC variables! Most importantly, they are very efficient to compute. We will use the more general formula (\ref{eq:Ageneral}) to study matrix elements of higher-twist light-ray operators at finite coupling in 
section~\ref{sec:zeroes}.

\section{The norm}\label{sec:norm}

Finally, the missing piece is the norm $\mathcal{N}$. In \cite{Basso:2022nny}, it was given by
\begin{equation}\label{eq:NTBA}
    \mathcal{N}^2=e^{-\mathcal{W}}\,\frac{\mathcal{D}_{\rm L}\,\mathcal{D}_{\rm R}}{\mathcal{D}}\,,
\end{equation}
where the $\mathcal{D}$'s are Fredholm determinants obtained by linearizing the TBA equations for the infinitely many $Y_{a,s}$ functions and integrating around the Bethe roots, while $\mathcal{W}$ is given by double integrals of the $Y_{a,0}$'s accounting for interactions among the wrapping mirror particles and the physical magnons, see \cite{Basso:2022nny} for formulas.

It has long been expected that the norm can also be written in terms of the QSC. For structure constants at weak coupling in $\mathcal{N}=4$ SYM, this is clear from the separation of variables formulas of \cite{Bercini:2022jxo,Jiang:2015lda,Bargheer:2025kli,Bargheer:2026kon}, and from many works on separation of variables for other observables \cite{Cavaglia:2018lxi,Giombi:2018qox,Giombi:2018hsx,Caetano:2020dyp}, field theories \cite{Cavaglia:2021mft,Bercini:2026dmp} and spin chains \cite{Derkachov:2002tf,Gromov:2016itr,Gromov:2018cvh,Cavaglia:2019pow,Gromov:2019wmz,Gromov:2020fwh,Ekhammar:2023iph}.

The three main hints for rewriting the norm come from \cite{BBHV:toappear}, \cite{Bercini:2026dmp} and (\ref{eq:NTBA}). At weak coupling, we noticed in \cite{BBHV:toappear} that the norm of SL$(2)$ Baxter Q-functions at complex spin can be written as a variation of the quantization conditions (imposed at the poles of the complex spin Q-function \cite{Janik:2013nqa,Homrich:2024nwc}) with respect to the integrable charges. Soon after, \cite{Bercini:2026dmp} showed that the norm of operators in the 2D fishnet theory is given by a Jacobian of the QSC gluing conditions with respect to the integrable charges. Finally, in (\ref{eq:NTBA}), we see that the norm is given by a ratio of determinants, with the numerator breaking the left and right wings of the TBA apart. 

Combining the three hints enabled the (heavily AI-assisted) guess
\begin{equation}\label{eq:norm}
    \mathcal{N}^2=(-1)^{J_2+1}\frac{\omega^{34}_{+\infty}}{\omega^{12}_{+\infty}}\,\frac{\Gamma(2\tilde{M}_1)\,\Gamma(2\tilde{M}_2)}{\Gamma(2\hat{M}_1)\,\Gamma(2\hat{M}_2)}\,\frac{\det D_-}{\det D_+}\,,
\end{equation}
where $D_\pm$ are the Jacobians of the quantization conditions with respect to the QSC degrees of freedom
\begin{equation}
\label{eq:dets}
    D_\pm=\frac{\partial\big(\widetilde{\mathbf{P}}_a-\mu_{ac}\,\mathbf{P}^c\big)}{\partial\big(\mathbf{P}_b,\,\omega_\infty^{ij}\big)_\pm}\,.
\end{equation}
The $\pm$ variations in the denominator are given by deformations that preserve or break the left-right symmetry of the Q-system. The expression (\ref{eq:dets}) is formal, and its precise definition is given in appendix \ref{app:determinants}.

We do not have a derivation of (\ref{eq:norm}) from (\ref{eq:NTBA}). However, we checked that both formulas agree for a large number of states, including those with $(J_1, J_2) = (2,0), (3,0), (3,1), (4,2)$, spins up to $S=12$ and subleading classical twist states with no $(u \leftrightarrow -u)$ symmetry.

The crucial difference between (\ref{eq:NTBA}) and (\ref{eq:norm}) is that (\ref{eq:norm}) is given entirely in terms of the on-shell QSC solutions, and makes no reference to the physical magnons. It is significantly faster to evaluate for highly excited states, and can be continued analytically in spin, as we do next.

\section{Regge trajectories and decoupling zeroes}\label{sec:zeroes}

In this section we provide a check of the integrability formulas directly at finite coupling, and for non-trivial trajectories.

The basic idea, brought up in \cite{Homrich:2022cfq}, is that, for higher twist trajectories, the number of local operators grows with spin. For example, the number of SL$(2,\mathbf{R})$ primaries of the form
\begin{equation}
    \label{eq:twist3}
 \Tr\left( D^{S}_+\mathcal{Z}^3\right) + \texttt{permutations}
\end{equation}
grows as $2 \lfloor S/6 \rfloor + 1$ for even $S$.   

However, analyticity in spin requires all these operators to organize into Regge trajectories which exist at all spins. Necessarily, for any even spin $S$, infinitely many of these trajectories contain no local operator.

What happens to all these higher trajectories at these values of spin? Consistency with conformal Regge theory suggests they all dynamically decouple: the corresponding structure constants, continued in spin, must vanish at those points.
This was checked at weak coupling in $\mathcal{N}=4$ SYM in \cite{Homrich:2022cfq,Homrich:2024nwc}, and in the Wilson-Fisher CFT in \cite{Henriksson:2023cnh}.

\begin{figure}[t]
    \centering
    \includegraphics[width=\columnwidth]{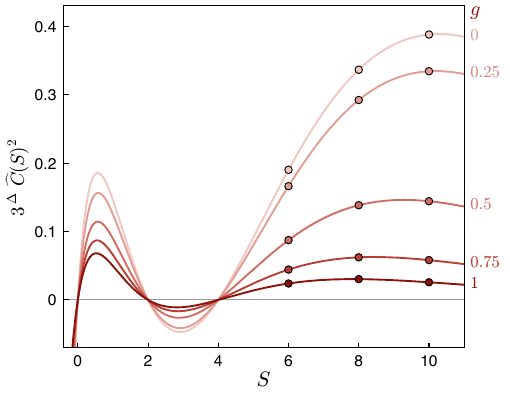}
    \caption{Structure constants with $(p_1,p_2)=(2,3)$ for the first subleading trajectory with R-charge $3$ in the SL$(2)$ sector, at couplings $g=0, 0.25, 0.5, 0.75, 1$, from light to dark red. Here $\widehat C^2=C_O^2\left[\frac{\sin(\pi\gamma/2)}{\pi\gamma/2}\right]^2$ with $\gamma=\Delta-S-3$, which removes the double-trace poles \cite{Minahan:2014usa,Korchemsky:2015cyx}. This trajectory has local operators at even $S\geq6$. Analyticity in spin suggests its structure constants must vanish at $S=0,2,4$ \cite{Homrich:2022cfq}. As we see, they do. We plot $3^\Delta\widehat C^2$.}
    \label{fig:zeros}
\end{figure}

The constraint must remain valid at finite coupling. We verify this for the first subleading trajectory of the form (\ref{eq:twist3}) in figure \ref{fig:zeros}. We note this trajectory is not even under $(u \leftrightarrow -u)$ and so it is somewhat more non-trivial from the QSC perspective.

\begin{figure*}[t]
    \centering
    \includegraphics[width=\textwidth]{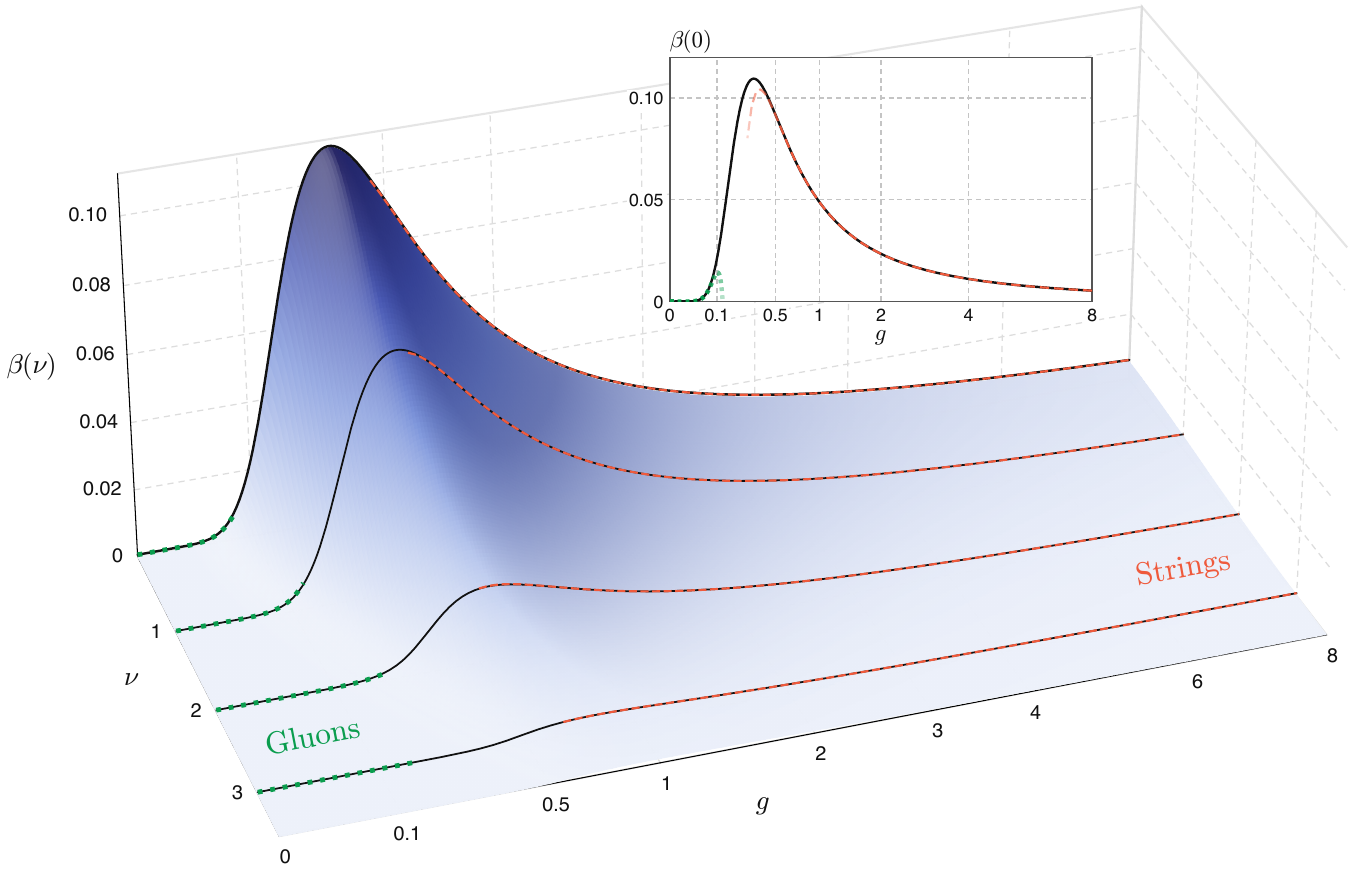}
    \caption{\textbf{The Pomeron coupling} at finite $g$. Black horizontal lines correspond to fixed $\nu$. Dotted green: weak coupling prediction (\ref{eq:weakcoupling}). Dashed red: strong coupling prediction (\ref{eq:pomeronstrong}). We find excellent agreement at both ends. Inset: $\beta(0)$. This plot is produced from over 300 complex $\Delta$ QSC solutions.} 
    \label{fig:pomeroncoupling}
\end{figure*}

\section{The Pomeron coupling}\label{sec:pomeron}

As our first application of (\ref{eq:norm}), we compute the leading Regge behavior of the correlator (\ref{eq:defH}). In the bulk, this corresponds to the near-forward high-energy graviton scattering \cite{Brower:2006ea,Cornalba:2006xk,Cornalba:2007fs,Costa:2012cb}.

As usual, define the coordinates
\begin{equation}
    z = \sigma e^\rho, \qquad \bar{z} = \sigma e^{-\rho}.
\end{equation}
The Regge limit is then obtained by $\sigma \rightarrow 0$ at fixed $\rho$, after continuing $\bar{z}$ clockwise around $\bar{z}=1$.

In this regime, the $s$-channel Euclidean OPE no longer converges. Indeed, upon continuation, the contribution of an operator with spin $j$ grows as $\sigma^{1-j}$, so that operators with high spin become increasingly important.\footnote{ Recall that we work in the QSC conventions, in which the superconformal multiplet labeled by $(\Delta,S)$ contains an operator with spin $j = S + 2$. }
Instead, we must first reorganize the sum over spins via the Sommerfeld-Watson transformation of the conformal partial-wave decomposition \cite{Costa:2012cb,Caron-Huot:2017vep}. This amounts to replacing the sum over spin by a contour integral at complex spin. The Regge limit suggests deforming this contour to the left. The leading behavior is controlled by the right-most singularities such that
\begin{equation}
    \label{eq:pomeronDelta}
    \Delta(S) = i \nu.
\end{equation}
In planar $\mathcal{N}=4$ SYM, this is the leading single-trace trajectory, and at this value it is called the Pomeron \cite{Kuraev:1977fs,Balitsky:1978ic,Kotikov:2000pm,Brower:2006ea}.

Following through this standard computation in our notation, we find the following leading-trajectory approximation of the Regge limit:
\begin{equation}\label{eq:regge}
    \sigma^4\mathcal{H}^\circlearrowright\simeq-\frac{\pi}{4}\!\int\! d\nu\,\frac{\nu\sin\nu\rho}{\sinh\rho}\Big(1+i\cot\frac{\pi j}{2}\Big)\beta(\nu)\,\sigma^{1-j}
\end{equation}
where $j=S(i\nu)+2$ is the spin of the leading Regge trajectory.
The Pomeron residue is then given by
\begin{equation}\label{eq:pomeronresidue}
    \beta(\nu)=
    \left.
    \frac{4\Gamma(2h)\Gamma(2h-1)}{\Gamma(h)^4}
    C_O^2\,\frac{dS}{d\Delta^2}
    \right|_{\Delta=i\nu}
    \,,
\end{equation}
with $h=(\Delta+S)/2$ and $C_O^2$ the continuation in spin of the leading-trajectory structure constants.

With the formulas of sections \ref{sec:qsc} and \ref{sec:norm}, this is now almost as easy to compute as the spin $j(\nu)$ itself! Our result is displayed in figure \ref{fig:pomeroncoupling}. We compare with the $O(g^6)$ result of \cite{Cornalba:2008qf,Costa:2012cb,Costa:2013zra} at weak coupling and, at strong coupling, with the fourth-order AdS Virasoro-Shapiro amplitude of \cite{Ekhammar:2026pxr}, see also \cite{Alday:2022xwz,Alday:2023mvu,Alday:2026ukh,Ekhammar:2026deo} for lower orders. The formulas are collected in appendix \ref{app:expansions}.

It would be very interesting to explore further the formalism of \cite{Caron-Huot:2020nem}, given that it is now simple to compute the CFT data of subleading Regge trajectories as well.

\section{Inverting the Pomeron}\label{sec:average}

While the s-channel OPE is completely invalid in the Regge limit, the t-channel (and u-channel) OPEs still converge, albeit increasingly slowly. 
Nevertheless, they must reproduce the scaling (\ref{eq:regge}). This is achieved by operators of large conformal spin $2h = \Delta +S$ and twist $2 \bar{h} = \Delta - S$.

Here, we use a light-cone bootstrap \cite{Fitzpatrick:2012yx,Komargodski:2012ek} type argument to estimate the average weight of these heavy single-trace operators to the graviton correlator, see notably \cite{Li:2017lmh,Meltzer:2019pyl} for the core idea. We will use these estimates to improve our computations in section \ref{sec:euclidean}. 

For that purpose, let us compute the $\text{dDisc}_t \mathcal{H}$ from both channels. In the s-channel, we have from (\ref{eq:regge})
\begin{equation}
    \label{eq:schanneldDisc}
     \sigma^4 \text{dDisc}_t \mathcal{H} \simeq \frac{\pi}{4}\!\int\! d\nu\,\frac{\nu\sin\nu\rho}{\sinh\rho}\beta(\nu)\,\sigma^{1-j}.
\end{equation}
Meanwhile, in the t-channel, we use the discontinuity of the Polyakov-Regge blocks \cite{Caron-Huot:2022sdy}
\begin{equation}
    \mathrm{dDisc}_t\,\mathcal{P}_{\Delta,S}(z,\bar z)
    = \frac{4\sin^2(\pi\bar h)}{(1-z)^4(1-\bar z)^4}\,
    g_{\Delta+2,S-2}(1-z,1-\bar z)\,,
\end{equation}
with $g$ the usual conformal blocks, see appendix \ref{app:dispersion}. From (\ref{eq:disp}) we find 
\begin{multline}
    \label{eq:tchannelddisc}
    \mathrm{dDisc}_t\,\mathcal{H}(z,\bar z)
    = \frac{4}{(1-z)^4(1-\bar z)^4}\\
    \times \sum_O C_O^2 \sin^2(\pi\bar h_O)\,
    g_{\Delta_O+2,S_O-2}(1-z,1-\bar z)\,.
\end{multline}

In the Regge limit, the sum (\ref{eq:tchannelddisc}) is dominated by $h, \bar{h} \to \infty$ with $h\sqrt{\sigma}, \bar{h}\sqrt{\sigma}$ fixed. The blocks can then be approximated as Bessels, see appendix \ref{app:dispersion}. Defining
\begin{equation}
    w_\mathcal{O} \equiv C_\mathcal{O}^2 \sin^2(\pi \bar{h})\frac{\Gamma(2h)\Gamma(2\bar{h} +2)}{\Gamma(h)^2\Gamma(\bar{h}+1)^2}
\end{equation}
and writing $\mathcal{K}_H(z)\equiv K_0(2H\sqrt{z})$, we find
\begin{equation}
    \sigma^4\mathrm{dDisc}_t\mathcal{H}
    \!\simeq\! \frac{8\sigma^3}{\sinh\rho}
    \!\sum_{\mathcal{O}} w_{\mathcal{O}}
    [\mathcal{K}_H(\bar z)\mathcal{K}_{\bar H}(z)
    -(z\!\leftrightarrow\!\bar z)]\,,
\end{equation}
where $H = h - 1/2$, $\bar H = \bar h + 1/2$.\footnote{The shifts by half in $H$ and $\bar H$ are introduced to absorb the first subleading correction to the Bessel approximation. This helps in our later calculations where we apply the results of this section to finite $h$, $\bar{h}$.}

Next, we approximate the sum over states by a smooth average $\bar{w}(H,\bar{H})$, extended antisymmetrically to $H<\bar{H}$. We finally write the crossing equation
\begin{multline}
    \label{eq:crossingRegge}
    8\sigma^3 \int_0^\infty dH\,d\bar H\,
    \bar w(H,\bar H)\,\mathcal{K}_H(\bar z)\mathcal{K}_{\bar H}(z)\\
    \simeq \frac{\pi}{4}\int d\nu\,\nu\sin(\nu\rho)\,\beta(\nu)\,\sigma^{1-j}\,.
\end{multline}

The result can be readily inverted using the elementary Bessel integral
\begin{equation}
    \int_0^\infty dH H^{2 x - 1} \mathcal{K}_H(z) = \Gamma(x)^2 z^{-x}/4.
\end{equation}
We find
\begin{multline}
    \bar w(H,\bar H) \simeq \frac{\pi}{2}\int_{-\infty}^{\infty} d\nu\,
    \frac{\nu\,\beta(\nu)}
         {\Gamma^2\!\bigl(1+\tfrac{j+i\nu}{2}\bigr)\,
          \Gamma^2\!\bigl(1+\tfrac{j-i\nu}{2}\bigr)}\\
    \times (H\bar H)^{1+j}\,
    \sin\!\left(\nu\log\frac{H}{\bar H}\right),
    \label{eq:averageresult}
\end{multline}
which is the main result of this section. 

Since in practice we apply this formula at finite $H, \bar{H}$, in appendix \ref{app:inversion} we slightly improve (\ref{eq:averageresult}) by doing exact inversion of SL$(2)$ blocks using the techniques of \cite{Simmons-Duffin:2016wlq,Caron-Huot:2017vep}. It is the result in appendix \ref{app:inversion} that we actually use in the next section. It agrees to leading order in ${H,\bar{H}}$ with (\ref{eq:averageresult}). Using the simpler (\ref{eq:averageresult}) instead would change our results by at most $5\times 10^{-4}$ of the Konishi contribution.

It would be great to explore this inversion of Regge physics more systematically. In particular, it would be nice if a Tauberian argument \cite{Pappadopulo:2012jk,Qiao:2017xif,Mukhametzhanov:2018zja,Pal:2019zzr,Pal:2022vqc} could give a rigorous version of (\ref{eq:averageresult}).

\section{The graviton correlator}\label{sec:euclidean}

We are finally ready to compute the graviton amplitude at finite coupling. The idea is simple. We approximate (\ref{eq:disp})
by
\begin{equation}\label{eq:master}
\begin{aligned}
    \mathcal{H} \simeq {}& \mathcal{H}_{\text{sugra}}
    + \sum_{\mathcal{O}\,\in\,\text{light}} w_{\mathcal{O}}\,
    \hat{\mathcal{P}}_{\Delta_{\mathcal{O}},S_{\mathcal{O}}}\\
    &+ \int_{\text{heavy}} dH\,d\bar H\,
    \bar w(H,\bar H)\,\hat{\mathcal{P}}_{\Delta,S}\,,
\end{aligned}
\end{equation}
where $\Delta=H+\bar H$, $S=H-\bar H+1$ and
\begin{equation}
    \hat{\mathcal{P}}_{\Delta,S} \equiv
    \frac{\Gamma(h)^2\Gamma(\bar h+1)^2}
         {\Gamma(2h)\Gamma(2\bar h+2)}
    \frac{\mathcal{P}_{\Delta,S}}{\sin^2(\pi\bar h)}\,.
\end{equation}

\begin{figure*}[t]
    \centering
    \includegraphics[width=\textwidth]{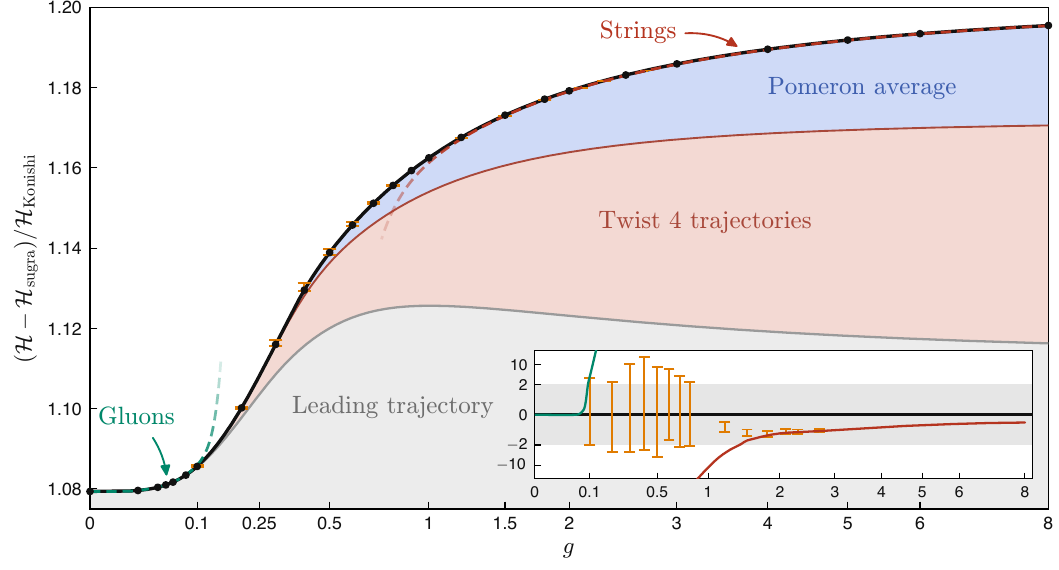}
    \caption{\textbf{Reduced correlator} $\mathcal{H}(z,\bar{z})$ with supergravity contribution subtracted, normalized by the Konishi contribution. We evaluate at the Euclidean point $z = \bar{z}^* = 0.1 + 0.7 i$. Our points are in black. At small coupling, it agrees with the four-loop gauge-theory computation \cite{He:2026uuv}. At strong coupling, it agrees with the fourth-order AdS Virasoro-Shapiro amplitude \cite{Ekhammar:2026pxr}. In the middle, it agrees with the numerical bootstrap result \cite{Caron-Huot:2024tzr}. The inset computes the residuals from other results to ours, with a y-axis rescaled by $10^4$, with linear scaling between $\pm 2$ (corresponding to our error bars), and logarithmic scale outside this range. In gray, we consider the contribution of the leading trajectory with spins up to $S=14$. In red, we consider the six trajectories of classical twist four which dominate at weak coupling, up to $S=14$. For $g>0.3$, we estimate the contribution of all other operators from the inversion of the leading Regge limit, in blue. }
    \label{fig:graviton}
\end{figure*}

At each coupling we compute the data $(\Delta_\mathcal{O}, w_\mathcal{O})$ for 61 operators with spin up to $S=14$. This includes operators of classical twist two and four. We also compute 74 additional operators of classical twist six at $g=0.4$.\footnote{Recall that the number of operators grows incredibly fast. Up to spin $S=14$ there are thousands of left-right symmetric operators with classical twist six.}
We select those that give the dominant contributions at weak coupling. 

We use this data to compute the light contribution in (\ref{eq:master}). In practice, we use this contribution only for operators of classical twist two and four, where our selection (with contributions averaged by the coupling) is roughly complete. 

All other operators are smeared and estimated from the Pomeron average. The exact prescription for the boundary of the contour of integration is explained in appendix \ref{app:inversion}. It is minimally fixed by requiring the correlator to satisfy a localization constraint exactly \cite{Binder:2019jwn}.

We first apply this method to a generic point in Euclidean kinematics, with $z = \bar{z}^* = 0.1 + 0.7 i$. We consider the normalized difference
\begin{equation}
    \frac{\mathcal{H} - \mathcal{H}_\text{sugra}}{\mathcal{H}_\text{Konishi}}
\end{equation}
from weak to strong coupling. At weak coupling, we use four-loop data from \cite{He:2026uuv}, see also \cite{Gonzalez-Rey:1998wyj,Eden:1998hh,Eden:2000mv,Bianchi:2000hn,Drummond:2013nda}. At strong coupling, we use the fourth-order AdS Virasoro-Shapiro amplitude of \cite{Ekhammar:2026pxr}, see also \cite{Goncalves:2014ffa,Binder:2019jwn,Chester:2020dja,Alday:2022xwz,Alday:2023mvu,Alday:2026ukh,Ekhammar:2026deo}. In between, we use the bootstrap bounds of \cite{Caron-Huot:2024tzr,boundsnote}.

Our results are shown in figure \ref{fig:graviton}. We show the contributions from classical twist 2, classical twist 4, and then the Pomeron average. 

For $g\leq 0.3$ we include only the first two contributions, which is sufficient. Indeed, only the leading trajectory contributes to the dispersive formula (\ref{eq:disp}) at weak coupling \cite{Caron-Huot:2022sdy,Dempsey:2025yiv}. Formulas in our conventions are in appendix \ref{app:expansions}. We estimate our error bars at roughly $2\times10^{-4}$ times the Konishi contribution, under which we agree with the bootstrap at all points.

It is quite interesting to see how well the Pomeron average, derived from deeply Lorentzian kinematics, works in this Euclidean setup. For example, at $g=8$, the twist 2 states contribute $93.5\%$ of the answer, the twist 4 states contribute $4.5\%$, and the Pomeron $2\%$.\footnote{At $g=8$, $99.998\%$ of the correlator is supergravity.  Here we are doing a precision study on top of that.} This contribution is more than two orders of magnitudes of our estimated error, which is quite good!

\begin{figure}[t]
    \centering
    \includegraphics[width=\columnwidth]{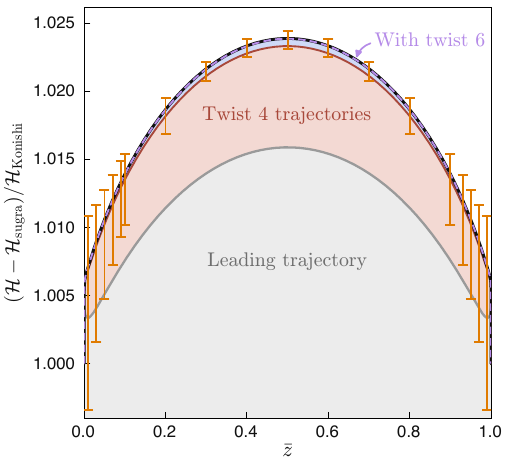}
    \caption{\textbf{Reduced correlator} $\mathcal{H}(z,\bar{z})$ with supergravity contribution subtracted, normalized by the Konishi contribution. We evaluate along the Lorentzian regime  (in the Euclidean sheet) with $z = 0.5$ and $0<\bar{z} <1$. The coupling is fixed to $g=0.4$. Yellow, gray, red, and blue are the same as in figure \ref{fig:graviton}. In purple we show the contribution of adding the leading classical twist six trajectories. At this coupling, it captures the entire Pomeron average (blue).}
    \label{fig:lorentzian}
\end{figure}

Next we consider a family of Lorentzian points on the Euclidean sheet, at $z = 1/2$ and $0<\bar{z} <1$ and fixed coupling $g=0.4$. In this plot, we also include a curve with only light contributions but including $74$ additional twist six operators (which are part of the smeared contribution in the black curve). The results are shown in figure \ref{fig:lorentzian}, and compared with the bootstrap results of \cite{Caron-Huot:2024tzr}.

Of course, (\ref{eq:master}) should fail in certain kinematical limits, where other data might be needed. The message of this paper is that various kinds of data can now be computed at finite coupling, and this is what makes figures \ref{fig:graviton} and \ref{fig:lorentzian} possible. We illustrate this again in the next section.

\section{The energy-energy correlator}\label{sec:eec}

As our final result, we compute the energy-energy correlator (EEC) at finite coupling in $\mathcal{N}=4$ SYM.

We follow \cite{Dempsey:2025yiv} closely. Define
\begin{equation}
\mathrm{EEC}(z)=\left(\frac{4\pi}{Q}\right)^2
\langle\mathcal E(\vec n_1)\mathcal E(\vec n_2)\rangle_Q\,,
\end{equation}
where $z=({1-\vec n_1\cdot\vec n_2})/{2}$. Here  $\mathcal E(\vec n)$ measures the energy per unit solid angle in the direction \(\vec n\), and the expectation value is taken in a state of total momentum \(q=(Q,\vec 0)\) created by the stress tensor.

Thanks to superconformal symmetry, this observable is independent of the polarization of the stress tensor and can be computed entirely from the four-point function (\ref{eq:defH}) \cite{Belitsky:2013bja,Belitsky:2013ofa,Korchemsky:2015ssa}.

Our strategy to compute the EEC starts from a dispersion relation in the detector angle $z$, proposed in \cite{Dempsey:2025yiv}.  It follows from
\begin{itemize}
    \item Analyticity in $z$ outside the known cuts at $z<0$ and $z>1$.
    \item Fast decay: $\lim_{|z|\to\infty} |z|^{-2} \text{EEC}(z) = 0 $.
\end{itemize}
The former holds at weak and strong coupling. We assume both hold at finite coupling, as did \cite{Dempsey:2025yiv}. Our numerical result will provide strong evidence that this assumption was correct.

The EEC can be expanded in partial waves:
\begin{equation}
    \text{EEC}(z) = 1 + \sum_{\ell\geq 2} c_\ell P_\ell(1-2z).
\end{equation}
Under the assumptions above, \cite{Dempsey:2025yiv} performed a Froissart-Gribov inversion for the multipole coefficients:
\begin{equation}
    c_\ell = L(\ell) + (-1)^\ell R(\ell) \label{eq:cell}
\end{equation} 
where
\begin{equation}
\begin{aligned}
    \label{eq:Froissart-Gribov}
L(\ell)&=\frac{2(2\ell+1)}{\pi}\int_{-\infty}^0
dz\,Q_\ell(1-2z)\,\mathrm{Disc}_0\,\mathrm{EEC}(z),\\
R(\ell)&=\frac{2(2\ell+1)}{\pi}\int_{-\infty}^0
dz\,Q_\ell(1-2z)\,\mathrm{Disc}_1\,\mathrm{EEC}(1-z).
\end{aligned}
\end{equation}
Here, we write $\ell$ as a function argument to emphasize that the integrands in (\ref{eq:Froissart-Gribov}) are analytic in $\ell$.

Remarkably, both $L(\ell)$ and $R(\ell)$ can be computed entirely from single-trace data. We will use very different strategies to compute each. From them we can reconstruct the multipoles and, in turn, the EEC.

\subsection{Left cut: light-ray OPE}

The branch point at $z=0$ derives from the collinear limit of the detectors. In this limit, one can perform the light-ray OPE \cite{Hofman:2008ar,Kologlu:2019mfz,Chang:2020qpj}. In this OPE, the cut at $z=0$ is manifest. 

The light-ray OPE receives contributions from every Regge trajectory of the theory. However, for the OPE of two calorimeters, representation theory fixes the spin of the fused light-ray to sit at $S=1$ \cite{Hofman:2008ar,Kologlu:2019mfz}, where we use the QSC convention of shifting spin by two units.
The OPE takes the form
\begin{multline}
    \mathrm{EEC}(z) \simeq \sum_i \frac{C_{\mathcal O}^2}{2}
    \frac{\Gamma(2h_i-1)}{\Gamma(h_i)^3\Gamma(1-h_i)}\\
    \times z^{h_i-3}\,{}_2F_1(h_i,h_i;2h_i;z)\,,
\end{multline}
where $i$ labels the Regge trajectories and $C_\mathcal{O}$ is the structure constant of the trajectory continued down to $S=1$. At this stage, the correlator receives contributions from both single and double traces. However, in the planar theory, double traces have integer conformal spin $h_i$ and thus drop from the discontinuity
\begin{multline} \label{eq:light-rayOPE}
    \mathrm{Disc}_0\,\mathrm{EEC}(z)
    =\frac{1}{2\pi}\sum_{i}
    C_{\mathcal O}^2\sin^2(\pi h_i)\,
    \frac{\Gamma(2h_i-1)}{\Gamma(h_i)^2}\\
    \times(-z)^{h_i-3}\,{}_2F_1(h_i,h_i;2h_i;z)\,.
\end{multline}
Here the sum runs over single traces only.

\begin{figure}[t]
    \centering
    \includegraphics[width=\columnwidth]{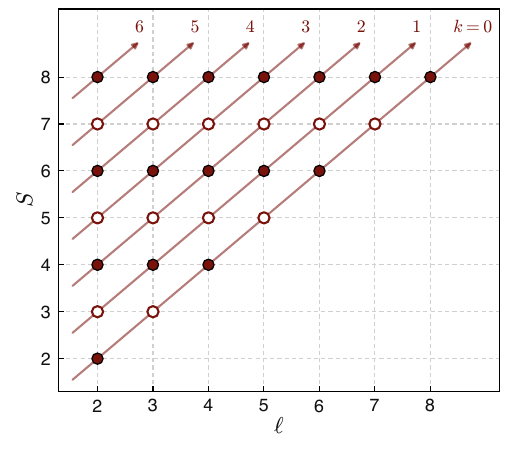}
    \caption{Contributions from the source-detector OPE (\ref{eq:sourceOPE}) to the $z>1$ cut in the EEC have a structure akin to the energy levels of the hydrogen atom. Rows correspond to operators of spin $S$ in a given Regge trajectory. Local operators correspond to red dots. Columns correspond to the EEC multipoles $c_\ell$. We compute the EEC right cut by resumming diagonal trajectories, as in the Regge trajectories of \cite{Regge:1959mz,Singh:1962qgg}. This includes summing over all positive integer spin points along the trajectories, regardless of whether they contain local operators, see (\ref{eq:magic}). In practice, odd spin points in the (even spin) leading trajectory contribute $1/3$ of the result.}
    \label{fig:triangle}
\end{figure}

\begin{figure}[t]
    \centering
    \includegraphics[width=\columnwidth]{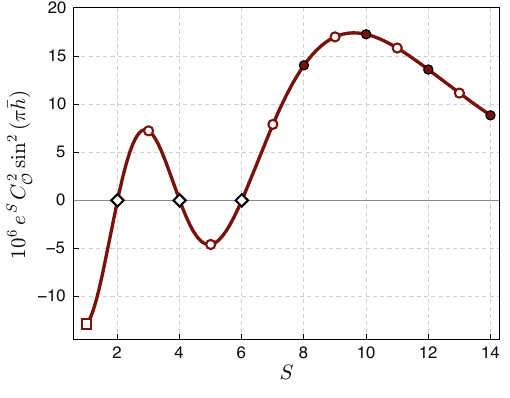}
    \caption{A higher-twist trajectory contributing to the stress-tensor correlator. It has physical operators at even $S\geq 8$. According to section \ref{sec:zeroes}, it should decouple at spins $S=0,2,4,6$. All other integers contribute to the sum (\ref{eq:magic}), even those in between the decoupling zeroes, to the left of the local operator points. The coupling on the y-axis is rescaled for visibility. The point at $S=1$ also contributes to the left cut via the light-ray OPE.}
    \label{fig:family}
\end{figure}

Our strategy to compute $L(\ell)$ is to consider the contribution of many trajectories to (\ref{eq:light-rayOPE}) and plug the result in (\ref{eq:Froissart-Gribov}).
In practice, we consider the leading trajectory and the six trajectories of classical twist 4 that dominate at weak coupling.  Both the conformal spin and the structure constants are computed with the QSC.
This is sufficient to obtain $L(\ell)$ to high precision.

For example, the relative contributions to our estimate of $L(2)$ at $g=3$ are given in table (\ref{tab:L2}).

The last few contributions are smaller than those of twist six trajectories, which contribute at the $0.005\%$ level and which we neglect. We keep them here to illustrate the precision of the method.

\begin{figure*}[t]
    \centering
    \includegraphics[width=\textwidth]{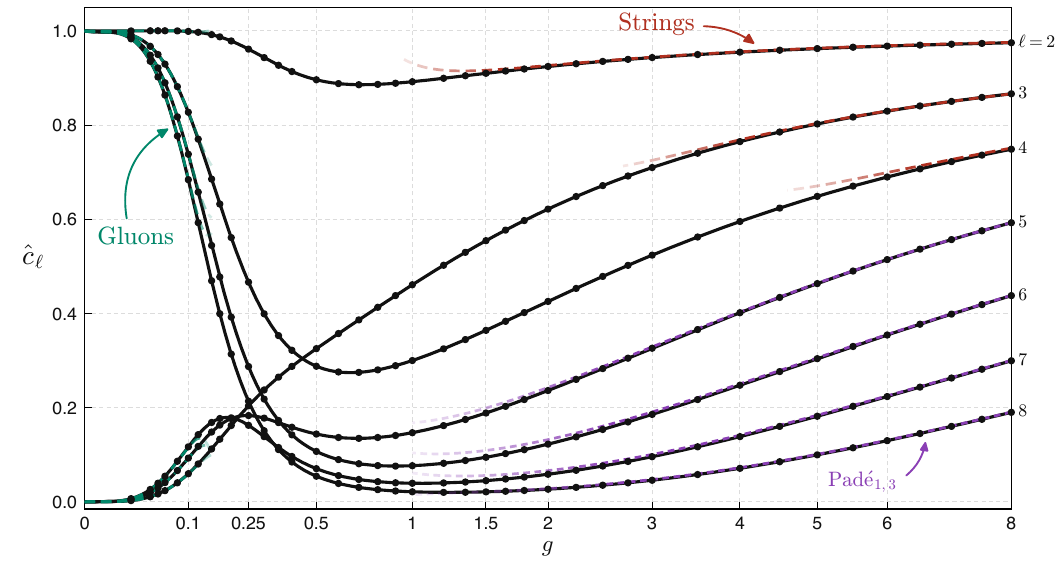}
   \caption{\textbf{Multipoles of the energy-energy correlator} from weak to strong coupling, for $\ell=2,\dots,8$. We plot $\hat c_\ell=c_\ell/c_\ell^{\rm ref}$ with $c_\ell^{\rm ref}=(2\ell+1)\left(1+\lambda/\lambda_\ell\right)^{-\ell/2}$, where $\lambda_\ell$, given in (\ref{eq:lambdal}), is chosen so that $\hat c_\ell\to1$ as $g\to\infty$. Our points are in black. Dashed green: four loops \cite{He:2026uuv}. Dashed red: strong coupling expansion \cite{Hofman:2008ar,Ren:2026zxs,Ekhammar:2026pxr}. For $\ell\geq5$, the strong coupling expansion is poor at $g=8$. Instead, we resum it into a Pad\'e$_{1,3}$ in $1/\sqrt{\lambda}$ (purple). Bootstrap bounds \cite{Dempsey:2025yiv} are omitted for visibility, but are satisfied throughout \cite{c4note}.}
    \label{fig:multipoles}
\end{figure*}

\subsection{Right cut: hydrogen atom}

To compute the right cut, we start from the source-detector OPE \cite{Kologlu:2019bco,Dempsey:2025yiv}
\begin{equation}
    \label{eq:sourceOPE}
    \mathrm{EEC}(z)=1+\sum_i\sum_{S=2,4,\ldots} 
C_{\mathcal O}^2\sin^2(\pi\bar h_{\mathcal O})
\mathcal K_{\Delta_{\mathcal O},S}(z),
\end{equation}
where we organize the sum over Regge trajectories $i$, and $\mathcal K_{\Delta_{\mathcal O},S}$ is an explicit polynomial of degree $S$ given in appendix \ref{app:dispersion}.

How can we compute a discontinuity from this expression? As we just said, every operator contributes a polynomial and thus has zero discontinuity! 
The idea is to use analyticity in both the spin $S$ and the angular momentum $\ell$ to reorganize the sum.

Since $\mathcal K_{\Delta_{\mathcal O},S}$  is a polynomial of degree $S$, it can only contribute to the multipoles $\ell \leq S$. The contribution of a given Regge trajectory
to the multipoles thus has the triangular structure of figure \ref{fig:triangle}. Each row corresponds to a local operator. Each column corresponds to a multipole. The idea is to analytically continue along the diagonals!
This is of course reminiscent of the hydrogen atom, from which Regge theory originates \cite{Regge:1959mz,Singh:1962qgg}, where the rows correspond to the principal quantum number $N$, and one continues along fixed $k = N-\ell$. Hence the title of this subsection.

\begin{table}[b]
\centering
\footnotesize
\begin{tabular}{@{}l@{\hspace{1em}}D{.}{.}{3.3}@{\hspace{1.8em}}l@{\hspace{1em}}D{.}{.}{2.5}@{}}
\hline\hline
\rule{0pt}{2.6ex}%
Trajectory & \multicolumn{1}{c@{\hspace{1.8em}}}{Share (\%)} & Trajectory & \multicolumn{1}{c@{}}{Share (\%)} \\[2pt]
\hline
\rule{0pt}{2.6ex}%
Leading & 99.75 & Twist four & 0.0247 \\
Twist four & 1.786 & & 0.00117 \\
 & -1.557 & & 0.00033 \\
 & & & -0.00005 \\[2pt]
\hline\hline
\end{tabular}
\caption{Relative contribution from various trajectories to the left-cut piece of the EEC multipole $c_2$.}
\label{tab:L2}
\end{table}

To make this sharp, let us project the OPE (\ref{eq:sourceOPE}) onto $\ell$
\begin{gather}
    \frac{c_\ell}{2\ell+1}
        = (-1)^\ell \sum_{\substack{k \geq 0\\ S\text{ even}}} b_k(\ell) \\[3pt]
    b_k(\ell)
        \equiv \sum_i C_{\mathcal{O}}^2 \sin^2(\pi \bar{h}_{\mathcal{O}})
        \int_0^1 dz\,P_\ell(2z-1)\,\mathcal{K}_{\Delta_{\mathcal{O}},S} \notag
\end{gather}
At fixed $k$, only finitely many coefficients of the polynomial $\mathcal{K}_{\Delta,S}$ contribute:
\begin{equation}
\begin{aligned}
b_k(\ell)={}&\sum_i C_{\mathcal O}^2
\sin^2(\pi\bar h_{\mathcal O})
\sum_{n=0}^k\mathcal K_{\Delta_{\mathcal O},\ell+k}^{(n)}\\
&\times\frac{\Gamma(\ell+k-n+1)^2}
{\Gamma(k-n+1)\Gamma(2\ell+k-n+2)},
\end{aligned}
\end{equation}
where
\begin{equation}
\mathcal K_{\Delta,S}(z)=
\sum_{n=0}^S\mathcal K_{\Delta,S}^{(n)}z^{S-n}.
\end{equation}

Now we see the advantage of reorganizing the sum along the diagonals. The $\mathcal K_{\Delta,S}^{(n)}$ are explicit analytic functions of $\Delta$ and $S$. At fixed $k$, we can thus analytically continue the $b_k(\ell)$ in $\ell$ by continuing $\Delta$ and $C_\mathcal{O}$ in spin just as we have been doing everywhere else in this paper.

Recall from (\ref{eq:cell}) that
\begin{equation}
    R(\ell) = \frac{c(\ell)^+ - c(\ell)^-}{2}
\end{equation}
where $c(\ell)^\pm$ are the continuations in spin of the even and odd multipole coefficients. With our reorganization, we find
\begin{equation}
       R(\ell) =  \frac{2 \ell + 1}{2} \sum_{k=0}^\infty b_k(\ell) \label{eq:magic}
\end{equation}
where the sum now runs over even and $\textbf{odd}$ integers! Hence we get contributions both from physical operators, and from the analytic continuation in spin in between them.

This equation is quite remarkable. Let us consider a particular trajectory of classical twist four in the theory, see figure \ref{fig:family}. This trajectory has its first local operator at $S=8$. Accordingly, section \ref{sec:zeroes} suggests it decouples at spins $S=0,2,4,6$. However,
equation (\ref{eq:magic}) suggests we must evaluate it in between the decoupling zeroes, e.g.\ at $S=3$ (and at every integer afterwards) to compute its contribution to the multipole $R(3)$.

\begin{figure}[t]
    \centering
    \includegraphics[width=\columnwidth]{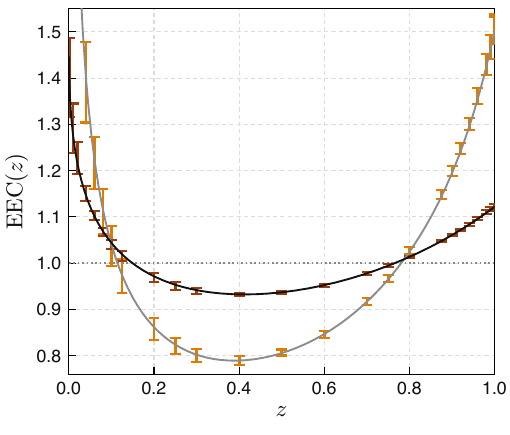}
    \caption{\textbf{The energy-energy correlator} computed from (\ref{eq:EECfinal}). Black: $g=1.2$. Gray: $g=0.6$. Yellow and orange: bootstrap bounds from \cite{Dempsey:2025yiv}.}
    \label{fig:eec}
\end{figure}

Equation (\ref{eq:magic}) is the basis for our computation of the right cut. In practice, we find that the convergence of the sum in $k$ is quite poor. For percent-level precision, (\ref{eq:magic}) is sufficient. However, we can achieve much higher precision by employing a trick based on section 4.3 of \cite{Homrich:2024nwc}.
Consider the generating function
\begin{equation}
    F_\ell(t) = \sum_{k=0}^\infty(-1)^k b_k(\ell) t^k
\end{equation}
so that $R(\ell) = (2\ell+1)/2 F_\ell(-1)$. Assuming\footnote{\textit{Just do it}.} that $F_\ell(t)$ is analytic outside the cut $t \in (1,\infty)$, we can reexpand $F_\ell$ in terms of the $\rho$ variable
\begin{equation}
    \rho = \frac{\sqrt{1-t} -1}{\sqrt{1-t}+1} \label{eq:rhomap}
\end{equation}
which simply reorganizes the series, but improves convergence exponentially, see table (\ref{tab:rho}).
\begin{center}
\makeatletter\def\@captype{table}\makeatother
\footnotesize
\begin{tabular}{@{}c@{\hspace{.6em}}l@{\hspace{.7em}}l@{\hspace{1.2em}}c@{\hspace{.6em}}l@{\hspace{.7em}}l@{}}
\hline\hline
\rule{0pt}{2.6ex}%
$k_\text{max}$ & No map & $\rho$ map & $k_\text{max}$ & No map & $\rho$ map \\[2pt]
\hline
\rule{0pt}{2.6ex}%
0 & $3.5\times10^{-1}$ & $3.5\times10^{-1}$ & 4 & $2.1\times10^{-2}$ & $3.7\times10^{-5}$ \\
1 & $1.5\times10^{-1}$ & $9.4\times10^{-3}$ & 5 & $1.2\times10^{-2}$ & $2.0\times10^{-7}$ \\
2 & $6.9\times10^{-2}$ & $5.5\times10^{-3}$ & 6 & $7.5\times10^{-3}$ & $2.1\times10^{-7}$ \\
3 & $3.6\times10^{-2}$ & $2.8\times10^{-4}$ & 7 & $4.8\times10^{-3}$ & $4.8\times10^{-8}$ \\[2pt]
\hline\hline
\end{tabular}
\caption{Relative error in $R(2)$ from partial sums of (\ref{eq:magic}) with or without the conformal map (\ref{eq:rhomap}). Here $g=1$. We sum over the leading trajectory and the three dominant (at weak coupling) twist four trajectories.}
\label{tab:rho}
\end{center}

It is enough to truncate the computation to spin $S=14$ in order to compute multipoles with $\ell \leq 8$. We consider the same seven trajectories we used for the left cut. Most are completely negligible: to percent precision in $c_\ell$ it is sufficient to keep the leading trajectory. All data is computed from the QSC.

\subsection{Result}

Combining the previous two subsections, we can use (\ref{eq:cell}) to compute the various EEC multipoles from weak to strong coupling.

We compare our integrability result to the four-loop data of \cite{He:2026uuv} and the fourth-order AdS Virasoro-Shapiro amplitude of \cite{Ekhammar:2026pxr}, see appendix \ref{app:expansions}. The result is in figure \ref{fig:multipoles}. We omit the bootstrap results from \cite{Dempsey:2025yiv} to keep the figure clean. All bootstrap constraints are satisfied.

Finally, the EEC itself can be found in figure \ref{fig:eec}. We reconstruct it as
\begin{equation}
    \text{EEC}(z) = 1 + \text{EEC}_L(z) + \sum_{\ell = 2}^8 R(\ell) P_\ell(2z-1) \label{eq:EECfinal}
\end{equation}
where we resum the left cut in $\ell\geq2$ analytically from the discontinuity computed in (\ref{eq:light-rayOPE}). Here we show the comparison with the bootstrap \cite{Dempsey:2025yiv}.
\section{Discussion}

There is a very practical sense in which we, as a community, have come to regard the spectral problem of planar $\mathcal N=4$ SYM as solved. We are now at the transition point from solving the spectrum to solving the dynamics.

It is worth reflecting on how we got this far. To compute a single black dot in figure \ref{fig:graviton} we had to combine integrability, dispersion relations, Regge theory, the light-cone bootstrap, and localization. To trust it, we needed a mountain of perturbative computations, string amplitudes, and the numerical bootstrap. To make sense of it, we needed holography. That it all comes together, in this one point, is a beautiful culmination of several decades of developments in quantum field theory.

Of course, the same figure can be read as an experiment in gravity. We have chosen to label its horizontal axis by the gauge coupling. We could, equally well, have labeled it by the radius of AdS, in string units. Read from right to left, we are then following a scattering experiment as we continuously shrink the space in which the strings interact. We now live in a world where we can sit down at our laptops, choose the size of the universe, and press enter.

\vfill
{\begin{center}{\textbf{ACKNOWLEDGMENTS}} \end{center}}

We thank Pedro Vieira for discussion. We thank Carlos Bercini, Ya{\u{g}}mur B{\"u}lb{\"u}l, David Simmons-Duffin and Pedro Vieira for collaboration on related topics.
This material is based upon work supported by the U.S. Department of Energy, Office of Science, Office of High Energy Physics, under Award Number DE-SC0011632.
{\begin{center}{\textbf{Use of AI}} \end{center}}

All computations and code used in this paper were produced by steering AI agents (Claude Opus 5.6, GPT-6.3 Astra).
The writing is my own, except for minor adjustments and equation typing. I take responsibility for the correctness of the results.

\textbf{Note to version 1}: an extended and more polished version of this paper should follow soon. Data will also be made available with version 2 (what is plotted can already be scraped from the vector figures). 

\clearpage
\appendix

\section{Dispersion relation and blocks}\label{app:dispersion}

Here we collect the formulas entering (\ref{eq:disp}) \cite{Caron-Huot:2022sdy}.
We use $u=z\bar z$ and $v=(1-z)(1-\bar z)$.

The supergravity term is
\begin{equation}\label{eq:sugra}
\begin{aligned}
    \mathcal{H}_{\rm sugra}&=-\partial_u\partial_v\left(1+u\partial_u+v\partial_v\right)F_1\,,\\
    F_1&=\frac{2\mathrm{Li}_2(z)-2\mathrm{Li}_2(\bar z)+\log(z\bar z)\log\frac{1-z}{1-\bar z}}{z-\bar z}\,.
\end{aligned}
\end{equation}

The Polyakov-Regge blocks are given by the Mellin formula
\begin{multline}\label{eq:PRblock}
    \mathcal{P}_{\Delta,S}=2\iint\frac{ds\,dt}{(4\pi i)^2}\,u^{\frac{s}{2}-4}\,v^{\frac{t}{2}-4}\,\Gamma\!\left(4-\tfrac{s}{2}\right)^2\\
    \times\Gamma\!\left(4-\tfrac{t}{2}\right)^2\,\Gamma\!\left(\tfrac{s+t}{2}-4\right)^2\\
    \times\sum_{m=0}^\infty\mathcal{Q}_m(16-s-t)\left[\frac{1}{s-s_m}+\frac{1}{t-s_m}\right]
\end{multline}
with $s_m=\Delta-S+4+2m$, where the contours pass to the left of the poles at $s_m$. The Mack polynomials \cite{Caron-Huot:2022sdy} are
\begin{multline}\label{eq:Mack}
    \mathcal{Q}_m(r)=-\frac{2\sin^2(\pi\bar h)\,\Gamma(2h)\Gamma(2h-1)\,\Gamma(\bar h-1+m)^2}{\pi^2\,\Gamma(h)^4\,m!\,\Gamma(\Delta+1+m)}\\
    \times\sum_{a+n\leq S-2}(-m)_a\,q_{a,n}\left(4-\tfrac{r}{2}\right)_n
\end{multline}
where $(x)_a$ is the Pochhammer symbol and $a,n\geq0$. The coefficients $q_{a,n}$ are fixed by $q_{0,S-2}=1$ and the recursion
\begin{equation}\label{eq:qrec}
\begin{aligned}
    &\big[(2a+n-S+2)(2\bar h+1+a)\\
    &\quad-(S+n)(S-2-n-a)\big]\,q_{a,n}\\
    &=(n+1)(\bar h+2+a+n)^2\,q_{a,n+1}\\
    &\quad+(n+1)(S-2n-a-3)\,q_{a-1,n+1}\\
    &\quad-2(S-1-a-n)\,q_{a-1,n}\,,
\end{aligned}
\end{equation}
with $q_{a,n}=0$ for $a<0$ or $a+n>S-2$.

We note the factor of $2$ in (\ref{eq:PRblock}) which is different from \cite{Caron-Huot:2022sdy}. This is to match our integrability conventions for the normalization of $\mathcal{O}_{20'}$. For us, Konishi at tree level has $C_O^2=1/6$.

The conformal blocks are
\begin{equation}\label{eq:confblocks}
\begin{aligned}
    g_{\Delta,J}(z,\bar z)&=\frac{z\bar z}{z-\bar z}\left[k_{\Delta+J}(z)\,k_{\Delta-J-2}(\bar z)-(z\leftrightarrow\bar z)\right],\\
    k_{2h}(z)&=z^{h}\,{}_2F_1(h,h;2h;z)\,.
\end{aligned}
\end{equation}
At large $h$ with $h\sqrt{z}$ fixed, they simplify through
\begin{equation}\label{eq:besselblock}
    k_{2h}(1-z)\simeq\frac{2\,\Gamma(2h)}{\Gamma(h)^2}\,K_0\!\left(2H\sqrt{z}\right),\qquad H=h-\tfrac12\,.
\end{equation}

Finally, the polynomials in the source-detector OPE (\ref{eq:sourceOPE}), see \cite{Kologlu:2019bco,Dempsey:2025yiv}, are
\begin{multline}\label{eq:Kpoly}
    \mathcal{K}_{\Delta,S}(z)=\frac{\Gamma(2h)\Gamma(2h-1)\Gamma(\bar h-1)^2\,\Gamma(S+3)}{\pi^2\,\Gamma(h)^4\,\Gamma(h+2)^2}\\
    \times\partial_z^2\bigg[z^2(1-z)^2\!\!\!\sum_{a+n\leq S-2}\!\!\!\!\tfrac{(n+2)!\,(\bar h-1)_a^2}{(-S-2)_a}\,q_{a,n}\,z^n\bigg]
\end{multline}
with the same coefficients $q_{a,n}$ as in (\ref{eq:Mack}).

\section{Jacobians}\label{app:determinants}

In this appendix we give the precise definition of the Jacobians $D_\pm$ in (\ref{eq:dets}), so that (\ref{eq:norm}) can be evaluated directly from a solution of the QSC.

\subsection{Variables}
We start by describing the QSC degrees of freedom we vary. These can be taken as the $\mathbf{P}_a$ and the $\omega^{ij}$. The $Q_{a|i}$, $\mathbf{Q}_i$ and $\mu_{ab}$ then follow from (\ref{eq:Qai}),  (\ref{eq:Qi}), (\ref{eq:mu}).

We can parametrize $\mathbf P_a$ with the harmonics $p_{a,m}$ of (\ref{eq:P}). Experimentally, we find that to the list of $p_{a,m}$ allowed by the asymptotics in (\ref{eq:P}) we must add $p_{1, \tilde{M}_1-1}$, which vanishes on the solution. This corresponds to considering the response of the QSC to a twist \cite{Kazakov:2015efa}, $\mathbf{P}_1 \rightarrow e^{\theta u}\mathbf{P}_1$, at large $u$.

For the $\omega^{ij}$, we note that their discontinuity across the cut is fixed by the $\mathbf{Q}_i$,
\begin{equation}\label{eq:disc}
    \widetilde{\omega}^{ij}-\omega^{ij}=\widetilde{\mathbf{Q}}^i\mathbf{Q}^j-\mathbf{Q}^i\widetilde{\mathbf{Q}}^j\,.
\end{equation}
Since $\omega^{ij}$ is $i$-periodic, this determines it up to a function without cuts, which we denote by $\omega^{ij}_\infty(u)$,
\begin{align}\label{eq:omdisp}
    \omega^{ij}(u)&=\omega^{ij}_\infty(u)-\int_{-2g}^{2g}\frac{dv}{2i}\,\big[\coth\pi(v-u)+1\big]\notag\\
    &\quad\times\big(\widetilde{\mathbf{Q}}^i\mathbf{Q}^j-\mathbf{Q}^i\widetilde{\mathbf{Q}}^j\big)(v)\,.
\end{align}
The function $\omega^{ij}_\infty(u)$ is $i$-periodic and has no cuts, so it contains
only a finite number of parameters,
\begin{equation}\label{eq:omzero}
    \omega^{ij}_\infty(u)=\hat{\omega}^{ij}_{+\infty}\,e^{2\pi u}+\omega^{ij}_{+\infty}+\hat{\omega}^{ij}_{-\infty}\,e^{-2\pi u}\,.
\end{equation}
We allow exponentials in $\omega^{13}_\infty$, which is standard for non-integer Lorentz spin
$S$, but also in $\omega^{14}_\infty$ and $\omega^{23}_\infty$. The latter allow for continuous transverse spin \cite{Alfimov:2018cms} and dimension. The latter two exponentials vanish on the solution, so that we recover quantized values of $\Delta$ and transverse spin, but
we find that we must include their variations. From our perspective, it is part of the guess.

The constants in (\ref{eq:omzero}) and the $p_{a,m}$ are the degrees of freedom of the QSC.

\subsection{Symmetry}

Left-right symmetric states satisfy $\mathbf{P}^a=\chi^{ab}\mathbf{P}_b$. However, off-shell we are allowed to vary $\mathbf{P}_a$ and
$\mathbf{P}^a$  independently. The $\pm$ in (\ref{eq:dets}) corresponds to variations that preserve
($+$) or break ($-$) the symmetry,
\begin{equation}\label{eq:pmP}
    \delta_\pm\mathbf{P}^a=\pm\chi^{ab}\,\delta_\pm\mathbf{P}_b\,.
\end{equation} 
To see what left-right symmetry means for $\omega^{ij}$, recall that exchanging the two wings exchanges upper and lower indices \cite{Gromov:2014caa}. Equation (\ref{eq:gluing}) then becomes
\begin{equation}\label{eq:gluinglow}
    \widetilde{\mathbf{Q}}_i=\omega_{ij}\,\mathbf{Q}^j\,,\qquad \omega_{ij}\,\omega^{jk}=\delta_i^k\,.
\end{equation}
Moving the indices back with $\mathbf{Q}^i=-\chi^{ij}\mathbf{Q}_j$, the exchange of the wings acts as
\begin{equation}\label{eq:exchange}
    \omega^{ij}\leftrightarrow \chi^{ik}\,\omega_{kl}\,\chi^{lj}\,,\qquad \omega_{ij}=-\tfrac12\,\epsilon_{ijkl}\,\omega^{kl}\,,
\end{equation}
where the second equation follows from $\mathrm{Pf}\,\omega=1$. In components, this is simply
\begin{equation}\label{eq:swap}
    \omega^{14}\leftrightarrow\omega^{23}\,,
\end{equation}
while $\omega^{12}$, $\omega^{34}$, $\omega^{13}$ and $\omega^{24}$ are invariant.  The variations that preserve the symmetry and normalization are those such that
\begin{equation}\label{eq:pomega}
    \delta_+\omega^{14}=\delta_+\omega^{23}\,,\qquad \delta_+\mathrm{Pf}\,\omega=0\,,
\end{equation}
where the second condition is our normalization condition. It is a linear constraint on the variation of the $\omega^{12}$, $\omega^{34}$, $\omega^{13}$ and $\omega^{24}$. In total, we find 4 (function-valued) variations that preserve the symmetry.  The remaining variation
\begin{equation}\label{eq:momega}
\begin{aligned}
    &\delta_-\omega^{14}=-\delta_-\omega^{23}\,,\\
    &\delta_-\omega^{12}=\delta_-\omega^{34}=\delta_-\omega^{13}=\delta_-\omega^{24}=0\,,
\end{aligned}
\end{equation}
breaks the left-right symmetry.

\subsection{Redundancies}

Solutions of the QSC are redundant under rotations of the index of $\mathbf{P}_a$:
\begin{equation}
    \mathbf{P}_a \rightarrow h_a^b \mathbf{P}_b, \qquad \det h =1.
\end{equation}
This is the so-called H-symmetry of \cite{Gromov:2014caa}, and derives from the SO$(6)$ rotations of $S^5$.

We use this freedom to fix some of the coefficients $p_{a,m}$, which we do not vary. Equivalently, these variations preserve the quantization conditions, so the
corresponding linear combination of columns of (\ref{eq:dets}) vanishes, and one
of the columns can be removed. Some of this redundancy was used to order $\tilde M_1>\tilde M_2>\tilde M_3>\tilde M_4$. With the remaining symmetry, we choose
not to vary
\begin{equation}\label{eq:dropped}
\begin{aligned}
    \delta_+:&\quad p_{3,\tilde{M}_2}\,,\;p_{3,\tilde{M}_3}\,,\;p_{4,\tilde{M}_1}\,,\;
    p_{4,\tilde{M}_2}\,,\;p_{4,\tilde{M}_3}\,,\;p_{4,\tilde{M}_4}\,,\\
    \delta_-:&\quad p_{4,\tilde{M}_2}\,,\;p_{4,\tilde{M}_3}\,,\;p_{4,\tilde{M}_4}\,.
\end{aligned}
\end{equation}
The two lists differ because some rotations $h$ are only compatible with one of the signs in
(\ref{eq:pmP}) at fixed $\chi$.

Another set of redundancies allows us to fix some of the $\hat{\omega}^{ij}_{\pm\infty}$. Changing the spin of the solution corresponds to
 a particular variation of the $\mathbf{P}_a$ and $\omega^{ij}$ which preserves the quantization conditions (\ref{eq:mu}). It is thus redundant. 
 Since we allow for the exponentials in (\ref{eq:omzero}) and for the twist $\theta$, the same is true for changes of the dimension $\Delta$, of the twist $\theta$, and  of the transverse spin. We use the spin and the twist to remove $\hat{\omega}^{13}_{\pm\infty}$, the dimension to remove $\hat{\omega}^{14}_{-\infty}+\hat{\omega}^{23}_{-\infty}$, and the transverse spin to remove $\hat{\omega}^{14}_{-\infty}-\hat{\omega}^{23}_{-\infty}$ from the list of independent variables.

In summary, the independent coefficients of $\omega^{ij}$ that we \textbf{do} vary are
\begin{equation}\label{eq:varied}
\begin{aligned}
    \delta_+:&\quad \log\omega^{12}_{+\infty}\,,\;\omega^{13}_{+\infty}\,,\;
    \omega^{24}_{+\infty}\,,\;\omega^{14}_{+\infty}+\omega^{23}_{+\infty}\,,\;\hat{\omega}^{14}_{+\infty}+\hat{\omega}^{23}_{+\infty}\,,\\
    \delta_-:&\quad \omega^{14}_{+\infty}-\omega^{23}_{+\infty}\,,\;\hat{\omega}^{14}_{+\infty}-\hat{\omega}^{23}_{+\infty}\,,
\end{aligned}
\end{equation}
where the $\log$ is immaterial and used to simplify the main text formulas.

\subsection{Quantization conditions}

The quantization conditions are\footnote{On the cut, $\omega^{ij}$ in $\mu_{ab}$ is understood as the average of its
values on the two sides. This choice only matters to compute the off-shell variations. }
\begin{equation}
    V_a\equiv\widetilde{\mathbf P}_a-\mu_{ab}\,\mathbf P^b =0.
\end{equation}

The $V_a$ can also be parametrized by the harmonics
\begin{equation}\label{eq:harmonics}
    V_a=\sum_n v_{a,n}\left(\frac{x}{g}\right)^n\,,
\end{equation}
where $n$ is integer (half-integer) for even (odd) $J_1+J_2$.
Not all $v_{a,n}$ are independent. It is sufficient to impose the quantization conditions on one side of the cut. The two sides are related by
\begin{equation}\label{eq:reflection}
    \delta_\pm V_a(x)=\mp\,\mu_{ab}\,\chi^{bc}\,\delta_\pm V_c(1/x)\,,
\end{equation}
and so it is sufficient to impose the quantization conditions
\begin{equation}\label{eq:rows}
    v_{1,n}\,,\;v_{2,n}\;\;(n\geq 0)\,,\qquad
    v_{3,n}\,,\;v_{4,n}\;\;(n>0)\,,
\end{equation}
which is half of the harmonics. 

\subsection{Determinants}

The coefficients $p_{a,m}$ in (\ref{eq:P}) and the quantization conditions (\ref{eq:rows}) are in one-to-one correspondence,
\begin{equation}\label{eq:pairing}
\begin{aligned}
    m>0:&\quad p_{a,m}\leftrightarrow v_{a,m}\,,\\
    m\leq 0:&\quad p_{4,m}\leftrightarrow v_{1,-m}\,,\quad p_{3,m}\leftrightarrow v_{2,-m}\,.
\end{aligned}
\end{equation}
The coefficients we dropped in (\ref{eq:dropped}) leave some conditions without a pair. One of them is the ``twist" pair $p_{1,\tilde M_1-1}\leftrightarrow v_{1,\tilde M_1-1}\,$. The others, which we denote by $v'$, are
\begin{equation}\label{eq:free}
\begin{aligned}
    \delta_+:&\quad v_{1,\tilde M_2-1}\,,\;v_{2,\tilde M_2-1}\,,\;v_{3,\tilde M_2}\,,\;v_{4,\tilde M_2}\,,\;v_{4,\tilde M_1}\,,\\
    \delta_-:&\quad v_{1,\tilde M_2-1}\,,\;v_{4,\tilde M_2}\,,
\end{aligned}
\end{equation}
as many as the $\omega$'s in (\ref{eq:varied}). The Jacobians are then
\begin{equation}\label{eq:blocks}
    D_\pm=\begin{pmatrix}
    \dfrac{\partial v'}{\partial \omega} & \dfrac{\partial v'}{\partial p}\\[10pt]
    \dfrac{\partial v}{\partial \omega} & \dfrac{\partial v}{\partial p}
    \end{pmatrix}_{\!\pm}\,.
\end{equation}

Explicitly, for the operators appearing in the $\mathcal{O}_{20'}$ correlator, we have
\begin{equation}\label{eq:Dplus}
    D_+=\resizebox{0.7\columnwidth}{!}{$
    \begin{pmatrix}
    \dfrac{\partial v_{1,0}}{\partial \log\omega^{12}_{+\infty}} & \dfrac{\partial v_{1,0}}{\partial \omega^{13}_{+\infty}} & \dfrac{\partial v_{1,0}}{\partial \omega^{24}_{+\infty}} & \dfrac{\partial v_{1,0}}{\partial (\omega^{14}_{+\infty}+\omega^{23}_{+\infty})} & \dfrac{\partial v_{1,0}}{\partial (\hat\omega^{14}_{+\infty}+\hat\omega^{23}_{+\infty})} & \dfrac{\partial v_{1,0}}{\partial p_{1,1}} & \dfrac{\partial v_{1,0}}{\partial p_{2,1}} & \dfrac{\partial v_{1,0}}{\partial p_{1,2}} & \dfrac{\partial v_{1,0}}{\partial p_{2,2}} & \cdots\\[9pt]
    \dfrac{\partial v_{2,0}}{\partial \log\omega^{12}_{+\infty}} & \dfrac{\partial v_{2,0}}{\partial \omega^{13}_{+\infty}} & \dfrac{\partial v_{2,0}}{\partial \omega^{24}_{+\infty}} & \dfrac{\partial v_{2,0}}{\partial (\omega^{14}_{+\infty}+\omega^{23}_{+\infty})} & \dfrac{\partial v_{2,0}}{\partial (\hat\omega^{14}_{+\infty}+\hat\omega^{23}_{+\infty})} & \dfrac{\partial v_{2,0}}{\partial p_{1,1}} & \dfrac{\partial v_{2,0}}{\partial p_{2,1}} & \dfrac{\partial v_{2,0}}{\partial p_{1,2}} & \dfrac{\partial v_{2,0}}{\partial p_{2,2}} & \cdots\\[9pt]
    \dfrac{\partial v_{3,1}}{\partial \log\omega^{12}_{+\infty}} & \dfrac{\partial v_{3,1}}{\partial \omega^{13}_{+\infty}} & \dfrac{\partial v_{3,1}}{\partial \omega^{24}_{+\infty}} & \dfrac{\partial v_{3,1}}{\partial (\omega^{14}_{+\infty}+\omega^{23}_{+\infty})} & \dfrac{\partial v_{3,1}}{\partial (\hat\omega^{14}_{+\infty}+\hat\omega^{23}_{+\infty})} & \dfrac{\partial v_{3,1}}{\partial p_{1,1}} & \dfrac{\partial v_{3,1}}{\partial p_{2,1}} & \dfrac{\partial v_{3,1}}{\partial p_{1,2}} & \dfrac{\partial v_{3,1}}{\partial p_{2,2}} & \cdots\\[9pt]
    \dfrac{\partial v_{4,1}}{\partial \log\omega^{12}_{+\infty}} & \dfrac{\partial v_{4,1}}{\partial \omega^{13}_{+\infty}} & \dfrac{\partial v_{4,1}}{\partial \omega^{24}_{+\infty}} & \dfrac{\partial v_{4,1}}{\partial (\omega^{14}_{+\infty}+\omega^{23}_{+\infty})} & \dfrac{\partial v_{4,1}}{\partial (\hat\omega^{14}_{+\infty}+\hat\omega^{23}_{+\infty})} & \dfrac{\partial v_{4,1}}{\partial p_{1,1}} & \dfrac{\partial v_{4,1}}{\partial p_{2,1}} & \dfrac{\partial v_{4,1}}{\partial p_{1,2}} & \dfrac{\partial v_{4,1}}{\partial p_{2,2}} & \cdots\\[9pt]
    \dfrac{\partial v_{4,2}}{\partial \log\omega^{12}_{+\infty}} & \dfrac{\partial v_{4,2}}{\partial \omega^{13}_{+\infty}} & \dfrac{\partial v_{4,2}}{\partial \omega^{24}_{+\infty}} & \dfrac{\partial v_{4,2}}{\partial (\omega^{14}_{+\infty}+\omega^{23}_{+\infty})} & \dfrac{\partial v_{4,2}}{\partial (\hat\omega^{14}_{+\infty}+\hat\omega^{23}_{+\infty})} & \dfrac{\partial v_{4,2}}{\partial p_{1,1}} & \dfrac{\partial v_{4,2}}{\partial p_{2,1}} & \dfrac{\partial v_{4,2}}{\partial p_{1,2}} & \dfrac{\partial v_{4,2}}{\partial p_{2,2}} & \cdots\\[9pt]
    \dfrac{\partial v_{1,1}}{\partial \log\omega^{12}_{+\infty}} & \dfrac{\partial v_{1,1}}{\partial \omega^{13}_{+\infty}} & \dfrac{\partial v_{1,1}}{\partial \omega^{24}_{+\infty}} & \dfrac{\partial v_{1,1}}{\partial (\omega^{14}_{+\infty}+\omega^{23}_{+\infty})} & \dfrac{\partial v_{1,1}}{\partial (\hat\omega^{14}_{+\infty}+\hat\omega^{23}_{+\infty})} & \dfrac{\partial v_{1,1}}{\partial p_{1,1}} & \dfrac{\partial v_{1,1}}{\partial p_{2,1}} & \dfrac{\partial v_{1,1}}{\partial p_{1,2}} & \dfrac{\partial v_{1,1}}{\partial p_{2,2}} & \cdots\\[9pt]
    \dfrac{\partial v_{2,1}}{\partial \log\omega^{12}_{+\infty}} & \dfrac{\partial v_{2,1}}{\partial \omega^{13}_{+\infty}} & \dfrac{\partial v_{2,1}}{\partial \omega^{24}_{+\infty}} & \dfrac{\partial v_{2,1}}{\partial (\omega^{14}_{+\infty}+\omega^{23}_{+\infty})} & \dfrac{\partial v_{2,1}}{\partial (\hat\omega^{14}_{+\infty}+\hat\omega^{23}_{+\infty})} & \dfrac{\partial v_{2,1}}{\partial p_{1,1}} & \dfrac{\partial v_{2,1}}{\partial p_{2,1}} & \dfrac{\partial v_{2,1}}{\partial p_{1,2}} & \dfrac{\partial v_{2,1}}{\partial p_{2,2}} & \cdots\\[9pt]
    \dfrac{\partial v_{1,2}}{\partial \log\omega^{12}_{+\infty}} & \dfrac{\partial v_{1,2}}{\partial \omega^{13}_{+\infty}} & \dfrac{\partial v_{1,2}}{\partial \omega^{24}_{+\infty}} & \dfrac{\partial v_{1,2}}{\partial (\omega^{14}_{+\infty}+\omega^{23}_{+\infty})} & \dfrac{\partial v_{1,2}}{\partial (\hat\omega^{14}_{+\infty}+\hat\omega^{23}_{+\infty})} & \dfrac{\partial v_{1,2}}{\partial p_{1,1}} & \dfrac{\partial v_{1,2}}{\partial p_{2,1}} & \dfrac{\partial v_{1,2}}{\partial p_{1,2}} & \dfrac{\partial v_{1,2}}{\partial p_{2,2}} & \cdots\\[9pt]
    \dfrac{\partial v_{2,2}}{\partial \log\omega^{12}_{+\infty}} & \dfrac{\partial v_{2,2}}{\partial \omega^{13}_{+\infty}} & \dfrac{\partial v_{2,2}}{\partial \omega^{24}_{+\infty}} & \dfrac{\partial v_{2,2}}{\partial (\omega^{14}_{+\infty}+\omega^{23}_{+\infty})} & \dfrac{\partial v_{2,2}}{\partial (\hat\omega^{14}_{+\infty}+\hat\omega^{23}_{+\infty})} & \dfrac{\partial v_{2,2}}{\partial p_{1,1}} & \dfrac{\partial v_{2,2}}{\partial p_{2,1}} & \dfrac{\partial v_{2,2}}{\partial p_{1,2}} & \dfrac{\partial v_{2,2}}{\partial p_{2,2}} & \cdots\\[9pt]
    \vdots & \vdots & \vdots & \vdots & \vdots & \vdots & \vdots & \vdots & \vdots & \ddots
    \end{pmatrix}$}\,,
\end{equation}
\begin{equation}\label{eq:Dminus}
    D_-=\resizebox{0.7\columnwidth}{!}{$
    \begin{pmatrix}
    \dfrac{\partial v_{1,0}}{\partial (\omega^{14}_{+\infty}-\omega^{23}_{+\infty})} & \dfrac{\partial v_{1,0}}{\partial (\hat\omega^{14}_{+\infty}-\hat\omega^{23}_{+\infty})} & \dfrac{\partial v_{1,0}}{\partial p_{1,1}} & \dfrac{\partial v_{1,0}}{\partial p_{2,1}} & \dfrac{\partial v_{1,0}}{\partial p_{3,0}} & \dfrac{\partial v_{1,0}}{\partial p_{3,1}} & \dfrac{\partial v_{1,0}}{\partial p_{1,2}} & \dfrac{\partial v_{1,0}}{\partial p_{2,2}} & \cdots\\[9pt]
    \dfrac{\partial v_{4,1}}{\partial (\omega^{14}_{+\infty}-\omega^{23}_{+\infty})} & \dfrac{\partial v_{4,1}}{\partial (\hat\omega^{14}_{+\infty}-\hat\omega^{23}_{+\infty})} & \dfrac{\partial v_{4,1}}{\partial p_{1,1}} & \dfrac{\partial v_{4,1}}{\partial p_{2,1}} & \dfrac{\partial v_{4,1}}{\partial p_{3,0}} & \dfrac{\partial v_{4,1}}{\partial p_{3,1}} & \dfrac{\partial v_{4,1}}{\partial p_{1,2}} & \dfrac{\partial v_{4,1}}{\partial p_{2,2}} & \cdots\\[9pt]
    \dfrac{\partial v_{1,1}}{\partial (\omega^{14}_{+\infty}-\omega^{23}_{+\infty})} & \dfrac{\partial v_{1,1}}{\partial (\hat\omega^{14}_{+\infty}-\hat\omega^{23}_{+\infty})} & \dfrac{\partial v_{1,1}}{\partial p_{1,1}} & \dfrac{\partial v_{1,1}}{\partial p_{2,1}} & \dfrac{\partial v_{1,1}}{\partial p_{3,0}} & \dfrac{\partial v_{1,1}}{\partial p_{3,1}} & \dfrac{\partial v_{1,1}}{\partial p_{1,2}} & \dfrac{\partial v_{1,1}}{\partial p_{2,2}} & \cdots\\[9pt]
    \dfrac{\partial v_{2,1}}{\partial (\omega^{14}_{+\infty}-\omega^{23}_{+\infty})} & \dfrac{\partial v_{2,1}}{\partial (\hat\omega^{14}_{+\infty}-\hat\omega^{23}_{+\infty})} & \dfrac{\partial v_{2,1}}{\partial p_{1,1}} & \dfrac{\partial v_{2,1}}{\partial p_{2,1}} & \dfrac{\partial v_{2,1}}{\partial p_{3,0}} & \dfrac{\partial v_{2,1}}{\partial p_{3,1}} & \dfrac{\partial v_{2,1}}{\partial p_{1,2}} & \dfrac{\partial v_{2,1}}{\partial p_{2,2}} & \cdots\\[9pt]
    \dfrac{\partial v_{2,0}}{\partial (\omega^{14}_{+\infty}-\omega^{23}_{+\infty})} & \dfrac{\partial v_{2,0}}{\partial (\hat\omega^{14}_{+\infty}-\hat\omega^{23}_{+\infty})} & \dfrac{\partial v_{2,0}}{\partial p_{1,1}} & \dfrac{\partial v_{2,0}}{\partial p_{2,1}} & \dfrac{\partial v_{2,0}}{\partial p_{3,0}} & \dfrac{\partial v_{2,0}}{\partial p_{3,1}} & \dfrac{\partial v_{2,0}}{\partial p_{1,2}} & \dfrac{\partial v_{2,0}}{\partial p_{2,2}} & \cdots\\[9pt]
    \dfrac{\partial v_{3,1}}{\partial (\omega^{14}_{+\infty}-\omega^{23}_{+\infty})} & \dfrac{\partial v_{3,1}}{\partial (\hat\omega^{14}_{+\infty}-\hat\omega^{23}_{+\infty})} & \dfrac{\partial v_{3,1}}{\partial p_{1,1}} & \dfrac{\partial v_{3,1}}{\partial p_{2,1}} & \dfrac{\partial v_{3,1}}{\partial p_{3,0}} & \dfrac{\partial v_{3,1}}{\partial p_{3,1}} & \dfrac{\partial v_{3,1}}{\partial p_{1,2}} & \dfrac{\partial v_{3,1}}{\partial p_{2,2}} & \cdots\\[9pt]
    \dfrac{\partial v_{1,2}}{\partial (\omega^{14}_{+\infty}-\omega^{23}_{+\infty})} & \dfrac{\partial v_{1,2}}{\partial (\hat\omega^{14}_{+\infty}-\hat\omega^{23}_{+\infty})} & \dfrac{\partial v_{1,2}}{\partial p_{1,1}} & \dfrac{\partial v_{1,2}}{\partial p_{2,1}} & \dfrac{\partial v_{1,2}}{\partial p_{3,0}} & \dfrac{\partial v_{1,2}}{\partial p_{3,1}} & \dfrac{\partial v_{1,2}}{\partial p_{1,2}} & \dfrac{\partial v_{1,2}}{\partial p_{2,2}} & \cdots\\[9pt]
    \dfrac{\partial v_{2,2}}{\partial (\omega^{14}_{+\infty}-\omega^{23}_{+\infty})} & \dfrac{\partial v_{2,2}}{\partial (\hat\omega^{14}_{+\infty}-\hat\omega^{23}_{+\infty})} & \dfrac{\partial v_{2,2}}{\partial p_{1,1}} & \dfrac{\partial v_{2,2}}{\partial p_{2,1}} & \dfrac{\partial v_{2,2}}{\partial p_{3,0}} & \dfrac{\partial v_{2,2}}{\partial p_{3,1}} & \dfrac{\partial v_{2,2}}{\partial p_{1,2}} & \dfrac{\partial v_{2,2}}{\partial p_{2,2}} & \cdots\\[9pt]
    \vdots & \vdots & \vdots & \vdots & \vdots & \vdots & \vdots & \vdots & \ddots
    \end{pmatrix}$}\,.
\end{equation}

All that is left is to actually compute the variations!

\subsection{Variations}

Our goal is to compute 
\begin{equation}
    \delta V_a = \delta\widetilde{\mathbf P}_a-\mu_{ab}\,\delta\mathbf P^b-\delta\mu_{ab}\,\mathbf P^b
\end{equation}
for each allowed variation $\delta p_{a,n}$, $\delta \omega^{ij}_\infty$. 

We start with the former. The non-trivial part of the computation is the variation of $\mu_{ab}$. We simply follow the chain of definitions in 
section \ref{sec:qsc}, which give
\begin{equation}
\delta \mathbf{P}_a \rightarrow \delta Q_{a|i} \rightarrow \delta \mathbf{Q}_i \rightarrow \delta \omega^{ij} \rightarrow \delta \mu_{ab}
\end{equation}

By definition
\begin{equation}\label{eq:varP}
\begin{aligned}
    \delta\mathbf P_a&=\sum_m\frac{\delta p_{a,m}}{(gx)^m}\,,\quad
    \delta\widetilde{\mathbf P}_a=\sum_m\delta p_{a,m}\Big(\frac{x}{g}\Big)^m\,,\\
    \delta_\pm\mathbf P^a&=\pm\chi^{ab}\,\delta_\pm\mathbf P_b\,.
\end{aligned}
\end{equation}
The variation of $\mathbf{P}$ induces a variation on the $Q_{a|i}$. Defining
\begin{equation}
    \delta Q_{a|i}(u +i/2) =Q_{a|k}(u +i/2) y^k_i(u)
\end{equation}
we find
\begin{equation}\label{eq:yshift}
\begin{aligned}
    &y^k_i(u-i)-y^k_i(u)=s^k_i(u)\,,\\
    &s^k_i(u)\equiv Q^{b|k}(u-\tfrac{i}{2})\,\delta(\mathbf P_b\mathbf P^c)(u)\,Q_{c|i}(u+\tfrac{i}{2})\,,
\end{aligned}
\end{equation}
where $Q^{a|i}$ is the inverse of $Q_{a|i}$. The solution is
\begin{equation}\label{eq:ysol}
    y^k_i(u)=\int_{-\infty+i0}^{\infty+i0}\frac{dz}{2i}\,\big[\coth\pi(z-u)+1\big]\,s^k_i(z)\,.
\end{equation}
As usual, power divergences at infinity are regulated by analytic continuation (i.e. $\zeta$ regularization).

Next, we compute the response of $\mathbf Q^i$
\begin{equation}\label{eq:varQ}
\begin{aligned}
    \delta\mathbf Q^i&=-\delta\mathbf P_a\,Q^{a|i}(u+\tfrac{i}{2})-y^i_k\,\mathbf Q^k\,,\\
    \delta\widetilde{\mathbf Q}^i&=-\delta\widetilde{\mathbf P}_a\,Q^{a|i}(u+\tfrac{i}{2})-y^i_k\,\widetilde{\mathbf Q}^k\,,
\end{aligned}
\end{equation}
and then 
\begin{equation}\label{eq:varomega}
\begin{aligned}
    \delta\omega^{ij}(u)&=\delta\omega^{ij}_\infty(u)-\int_{-2g}^{2g}\frac{dv}{2i}\,\big[\coth\pi(v-u)+1\big]\\
    &\quad\times\delta\big(\widetilde{\mathbf Q}^i\mathbf Q^j-\mathbf Q^i\widetilde{\mathbf Q}^j\big)(v)\,.
\end{aligned}
\end{equation}

Here we need to be careful. Some pieces of $\omega^{ij}_\infty$ (i.e. those in (\ref{eq:varied})) are variables in the Jacobians, and some are implicit functions of the $p_{a,n}$ and respond to their variation.

When we vary $p_{a,n}$, the variables in (\ref{eq:varied}) are kept fixed. For the symmetry-preserving variations $\delta_+$, $\omega^{13}$ and $\omega^{34}$ must then respond, to preserve the behavior of $\mathrm{Pf}\,\omega$ at $u\to\pm\infty$. We take
\begin{equation}\label{eq:response}
\begin{aligned}
    \delta\omega^{13}_\infty&=-\hat\omega^{13}_{+\infty}\frac{\delta n^{24}_+}{n^{24}_+}\,e^{2\pi u}-\hat\omega^{13}_{-\infty}\frac{\delta n^{24}_-}{n^{24}_-}\,e^{-2\pi u}\,,\\
    \delta\omega^{34}_\infty&=\frac{\hat\omega^{13}_{-\infty}}{\omega^{12}_{-\infty}}\,\delta\omega^{24}_{-\infty}\,e^{-2\pi u}\,,
\end{aligned}
\end{equation}
where $n^{24}_\pm$ is the coefficient of $e^{\mp2\pi u}$ in $\omega^{24}$ at $u\to\pm\infty$. 
From (\ref{eq:omdisp}),
\begin{equation}\label{eq:n24}
\begin{aligned}
    n^{24}_\pm&=\pm\int_{-2g}^{2g}\frac{dv}{i}\,e^{\pm2\pi v}\big(\widetilde{\mathbf Q}^2\mathbf Q^4-\mathbf Q^2\widetilde{\mathbf Q}^4\big)\,,\\
    \delta\omega^{24}_{-\infty}&=-\int_{-2g}^{2g}\frac{dv}{i}\,\delta\big(\widetilde{\mathbf Q}^2\mathbf Q^4-\mathbf Q^2\widetilde{\mathbf Q}^4\big)\,.
\end{aligned}
\end{equation}
All other $\delta\omega^{ij}_\infty$ vanish, including $\delta\omega^{34}_{+\infty}$. For $\delta_-$, all of them vanish.

Finally
\begin{equation}\label{eq:varmu}
\begin{aligned}
    \delta\mu_{ab}&=Q_{a|i}(u+\tfrac{i}{2})\,Q_{b|j}(u+\tfrac{i}{2})\\
    &\quad\times\big(\delta\omega^{ij}+y^i_k\,\omega^{kj}+y^j_k\,\omega^{ik}\big)\,.
\end{aligned}
\end{equation}
The variation (\ref{eq:varmu}) is computed without imposing the constraints (\ref{eq:pomega}) and (\ref{eq:momega}). Projecting onto those constraints, we find
\begin{equation}\label{eq:project}
\begin{aligned}
    \delta_+\mu_{ab}&=\delta\mu_{ab}-\tfrac14\,\chi^{ab}\chi^{cd}\,\delta\mu_{cd}+\tfrac14\,\mu_{ab}\,\mu^{cd}\,\delta\mu_{cd}\,,\\
    \delta_-\mu_{ab}&=\tfrac14\,\chi^{ab}\chi^{cd}\,\delta\mu_{cd}\,,
\end{aligned}
\end{equation}
where $\mu^{ab}$ is the inverse of $\mu_{ab}$.

Next we vary $\omega^{ij}_\infty$ at fixed $p_{a,m}$. In this case, $\delta \mathbf{P}_a  = \delta Q_{a|i} = \delta\mathbf{Q}_i  = 0$,  
and (\ref{eq:varmu}) reduces to
\begin{equation}\label{eq:varmu2}
    \delta\mu_{ab}=Q_{a|i}(u+\tfrac{i}{2})\,Q_{b|j}(u+\tfrac{i}{2})\,\delta\omega^{ij}_\infty\,,
\end{equation}
again projected as in (\ref{eq:project}).

For $\delta_-$, only $\omega^{14}$ and $\omega^{23}$ change. The two variables in (\ref{eq:varied}) give simply $\delta_-\mu_{ab}=-\tfrac12\chi^{ab}$ and $-\tfrac12\chi^{ab}\,e^{2\pi u}$.

For $\delta_+$, we must also preserve $\mathrm{Pf}\,\omega=1$ at $u\to+\infty$. This forces $\omega^{34}$ and $\omega^{13}$ to change when we vary
\begin{equation}\label{eq:response2}
\begin{aligned}
    \log\omega^{12}_{+\infty}:&\;\; \delta\omega^{34}_\infty=-\omega^{34}_{+\infty}\,,\\
    \hat\omega^{14}_{+\infty}+\hat\omega^{23}_{+\infty}:&\;\; \delta\omega^{13}_\infty=\frac{n^{14}_+}{n^{24}_+}\,e^{2\pi u}\,,\\
    \omega^{24}_{+\infty}:&\;\; \delta\omega^{13}_\infty=\frac{n^{12}_+}{n^{24}_+}\,\frac{\hat\omega^{13}_{+\infty}}{\omega^{12}_{+\infty}}\,e^{2\pi u}\,,\\
    \delta\omega^{34}_\infty&=\frac{\hat\omega^{13}_{+\infty}\,e^{2\pi u}+\omega^{13}_{+\infty}}{\omega^{12}_{+\infty}}+\frac{\hat\omega^{13}_{-\infty}\,e^{-2\pi u}}{\omega^{12}_{-\infty}}\,,
\end{aligned}
\end{equation}
where $n^{ij}_+$ is given by (\ref{eq:n24}) with $24\to ij$.

\subsection{Result}
\label{sec:resultnorm}

The formulas in the previous subsection complete the computation of (\ref{eq:blocks}) for any left-right symmetric state. Each column is given by the harmonics
\begin{equation}\label{eq:column}
    \frac{\partial v_{a,n}}{\partial X}=\Big[\frac{\partial V_a}{\partial X}\Big]_n\,,
\end{equation}
where $[f]_n$ is the coefficient of $(x/g)^n$ in $f$, and $X$ is $p_{b,m}$ or one of the $\omega$'s. For $p_{b,m}$,
\begin{equation}\label{eq:pcolumn}
    \Big(\frac{\partial V_a}{\partial p_{b,m}}\Big)_\pm=\delta_{ab}\Big(\frac{x}{g}\Big)^m\mp\frac{\mu_{ac}\,\chi^{cb}}{(gx)^m}-\frac{\partial_\pm\mu_{ac}}{\partial p_{b,m}}\,\mathbf P^c\,,
\end{equation}
where $\partial_\pm\mu_{ac}$ is the projection (\ref{eq:project}) of (\ref{eq:varmu}), with
\begin{align}\label{eq:explicit}
    y^k_i(u)&=-\int_{-\infty+i0}^{\infty+i0}\frac{dz}{2i}\,\frac{\coth\pi(z-u)+1}{(gx)^m}\,\Big[Q^{b|k}(z-\tfrac{i}{2})\,\mathbf Q_i\notag\\
    &\qquad\pm\chi^{cb}\,Q_{c|i}(z+\tfrac{i}{2})\,\mathbf Q^k\Big]\,,\notag\\
    \frac{\partial\omega^{ij}}{\partial p_{b,m}}&=\frac{\partial\omega^{ij}_\infty}{\partial p_{b,m}}-\int_{-2g}^{2g}\frac{dv}{2i}\,\big[\coth\pi(v-u)+1\big]\notag\\
    &\quad\times\Big[r^i\,Q^{b|j}(v+\tfrac{i}{2})-y^i_k\,\widetilde{\mathbf Q}^k\mathbf Q^j+y^i_k\,\mathbf Q^k\widetilde{\mathbf Q}^j\notag\\
    &\qquad-(i\leftrightarrow j)\Big]\,,
\end{align}
where $r^i=(x/g)^m\,\mathbf Q^i-(gx)^{-m}\,\widetilde{\mathbf Q}^i$, and $\partial\omega^{ij}_\infty$ is given by (\ref{eq:response}). For the $\omega$'s in $D_-$,
\begin{equation}\label{eq:omegaminus}
\begin{aligned}
    \omega^{14}_{+\infty}-\omega^{23}_{+\infty}:&\quad -\tfrac12\,\mathbf P_a\,,\\
    \hat\omega^{14}_{+\infty}-\hat\omega^{23}_{+\infty}:&\quad -\tfrac12\,e^{2\pi u}\,\mathbf P_a\,,
\end{aligned}
\end{equation}
and in $D_+$,
\begin{equation}\label{eq:omegaplus}
\begin{aligned}
    \log\omega^{12}_{+\infty}:&\;\; \omega^{12}_{+\infty}W_{a;12}-\omega^{34}_{+\infty}W_{a;34}\,,\\
    \omega^{13}_{+\infty}:&\;\; W_{a;13}\,,\\
    \omega^{24}_{+\infty}:&\;\; W_{a;24}+\delta\omega^{34}_\infty W_{a;34}+\delta\omega^{13}_\infty W_{a;13}\,,\\
    \omega^{14}_{+\infty}+\omega^{23}_{+\infty}:&\;\; W_a\,,\\
    \hat\omega^{14}_{+\infty}+\hat\omega^{23}_{+\infty}:&\;\; e^{2\pi u}\Big[W_a+\frac{n^{14}_+}{n^{24}_+}W_{a;13}\Big]\,,
\end{aligned}
\end{equation}
where $W_a=\tfrac12(W_{a;14}+W_{a;23})$ and
\begin{equation}\label{eq:W}
    W_{a;ij}=Q_{a|i}(u+\tfrac{i}{2})\,\mathbf Q_j-Q_{a|j}(u+\tfrac{i}{2})\,\mathbf Q_i-\tfrac12\,\omega_{ij}\,\widetilde{\mathbf P}_a\,,
\end{equation}
with $\omega_{ij}$ as in (\ref{eq:exchange}). In the third line of (\ref{eq:omegaplus}), $\delta\omega^{34}_\infty$ and $\delta\omega^{13}_\infty$ are the changes that accompany a unit change of $\omega^{24}_{+\infty}$, given in the last two lines of (\ref{eq:response2}). For local operators they vanish.

In practice, the determinants are defined by truncating the matrices to the first $4N + 2$ rows and columns, and taking the limit $N\to \infty$. The convergence is exponential in $N$.

We believe a much shorter closed-form expression is possible. However, let us point out that, in practice, once implemented, the computation of the determinants with the formulas above is very efficient. Most of the operators computed in this paper take seconds to evaluate on a laptop once the QSC solution is given.

\section{Inverting SL$(2)$ blocks}\label{app:inversion}

In section \ref{sec:average} we considered the following inversion problem
\begin{equation}
    \label{eq:besselinv}
    \int_0^\infty dH H^{2 x - 1} \mathcal{K}_H(z) = \Gamma(x)^2 z^{-x}/4.
\end{equation}
Here we improve our approximation to $\bar w(H,\bar{H})$ by directly inverting the full SL$(2)$ block
\begin{equation}
\hat{k}_{2H +1} \equiv \frac{\Gamma(H + \frac{1}{2})^2}{2 \Gamma(2H + 1)} k_{2H+1}(1-z)
\end{equation}
which reduces to $ \mathcal{K}_H(z)$ at large conformal spin with fixed $H \sqrt{z}$. 

The first step is to replace the pure powers $z^{-x}$, which appear in the Regge limit asymptotics (\ref{eq:crossingRegge}), by the 1D mean field theory identity contribution $(y \equiv z/(1-z))^{-x}$, which is equally correct to the order we consider in the small $z$ limit. 

We can expand the MFT identity in the crossed channel \cite{Simmons-Duffin:2016wlq}:
\begin{equation}
    \label{eq:MFT}
    \begin{split}
    y^{-x} ={}& \sum_{n=0}^\infty \frac{4(H_0+n)}{\Gamma(x)^2}\frac{\Gamma(H_0+n+x-\tfrac{1}{2})}{\Gamma(H_0+n-x+\tfrac{3}{2})} \hat{k}_{2(H_0+n)+1} \\
    &+ \texttt{regular} 
    \end{split}
\end{equation}
where $\texttt{regular}$ stands for so-called Casimir-regular terms, of the form $z^m,  z^{m}\log z,$ etc. They are subleading in the Regge limit and outside our control. We will work modulo Casimir-regular terms. 

One beautiful observation from \cite{Simmons-Duffin:2016wlq} is that (\ref{eq:MFT}) works for \textit{any} $H_0$. Only Casimir-regular terms are affected by shifting $H_0$. We can thus average from $H_0$ to $H_0+1$, and replace the sum by an integral!
\begin{equation}
    \label{eq:mftinv}
    y^{-x} =  \int_{H_0}^\infty dH\,\frac{4H}{\Gamma(x)^2}\frac{\Gamma(H+x-\tfrac{1}{2})}{\Gamma(H-x+\tfrac{3}{2})}\,\hat{k}_{2H+1}\,.
\end{equation}
This is the inversion formula we are after. It replaces (\ref{eq:besselinv}), which inverts the block asymptotics, by (\ref{eq:mftinv}), which inverts the full block. Applying it to our crossing equation (\ref{eq:crossingRegge}) we find
\begin{align}
    \bar{w}(H,\bar{H})\simeq{}& \frac{\pi H\bar{H}}{2i}\int_{-\infty}^{\infty}\!d\nu\,\frac{\nu\,\beta(\nu)}{\Gamma^2\!\left(1+\tfrac{j+i\nu}{2}\right)\Gamma^2\!\left(1+\tfrac{j-i\nu}{2}\right)}\nonumber\\
    &\times\frac{\Gamma\!\left(H+\tfrac{1+j+i\nu}{2}\right)}{\Gamma\!\left(H+\tfrac{1-j-i\nu}{2}\right)}\frac{\Gamma\!\left(\bar{H}+\tfrac{1+j-i\nu}{2}\right)}{\Gamma\!\left(\bar{H}+\tfrac{1-j+i\nu}{2}\right)}\,,
    \label{eq:improvedaverage}
\end{align}
which is equivalent to (\ref{eq:averageresult}) at large $H,\bar{H}$.  This is the formula we will use in our numerics.

\begin{figure}[t]
    \centering
    \includegraphics[width=\columnwidth]{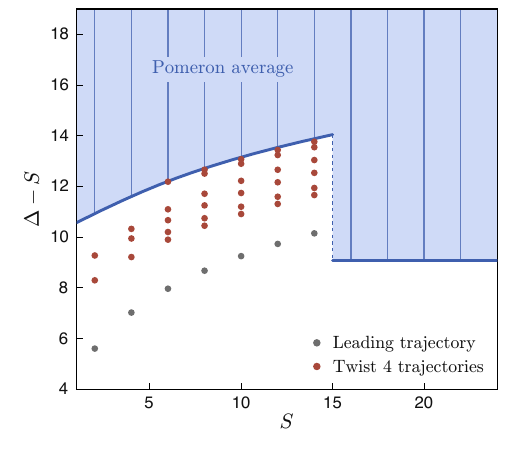}
    \caption{The region of integration for the heavy contribution in (\ref{eq:master}) at $g=1$.}
    \label{fig:region}
\end{figure}

We are left with the task of specifying the integration region in
(\ref{eq:master}). We write
\begin{equation}
    \int_{\text{heavy}} dH\,d\bar H
    = \frac12\int_1^\infty dS
    \int_{\Delta_0(S)}^\infty d\Delta\,.
\end{equation}
Note that the density vanishes at $S=1$ by antisymmetry.

In practice, we evaluate the spin integral by summing over even spin
\begin{equation}
    \frac{1}{2} \int_1^\infty dS \rightarrow\sum_{S=2,4,\dots} 
\end{equation}
so that we only need to evaluate the
integrand at physical spins.

For $S\leq 14$, we have already included the contribution of the twist four trajectories. We would like to start the average from where we expect twist six trajectories to sit.
The natural variable in which to estimate the gap between trajectories is $H\bar H$, which controls the Regge scaling
of (\ref{eq:averageresult}) at fixed $H/\bar H$. At fixed spin, a gap in $H\bar H$ is a gap in $\Delta^2$. 

Define 
\begin{equation}
\hat{\Delta}_4(S) = \frac{\sum_{\mathcal O \in \text{twist 4}} w_\mathcal O \Delta_\mathcal{O}}{\sum_{\mathcal O \in \text{twist 4}}  w_\mathcal O },
\end{equation} 
the average dimension of the classical
twist four operators, weighted by $w_{\mathcal O}$. We thus estimate
\begin{equation}
    \Delta_0^2(S)=\hat{\Delta}_4^2(S)
    +\left(\frac12+s\right)
    \left(\hat{\Delta}_4^2(S)-\Delta_2^2(S)\right),
\end{equation}
where $s$ is a small parameter we will tune soon. Here, $\Delta_2$ is the leading trajectory dimension.

For $S>14$, we have not included any operators in the light sum.
We would thus like the average to capture all trajectories including the leading one. Since we only have spectral data
up to $S=14$, we estimate $\Delta_0$ there and assume that the twist of the boundary remains
constant afterwards.  Namely, we take
\begin{equation}
    \Delta_0(S)=S+\tau_0\,,
\end{equation}
where
\begin{equation}
    (\tau_0+14)^2=\Delta_2^2(14)
    -\left(\frac12-s\right)
    \left(\hat{\Delta}_4^2(14)-\Delta_2^2(14)\right).
\end{equation}
Of course, we could improve this assumption by computing higher leading trajectory states (which are cheap), or using large-spin asymptotics (which can be computed from integrability \cite{Beisert:2006ez,Georgoudis:2026flq}), or a number of other prescriptions. None are needed for our purposes, at the precision to which we work.

Finally, we fix the parameter $s$ by requiring that (\ref{eq:master})  satisfy the leading localization constraint of \cite{Binder:2019jwn,Caron-Huot:2024tzr}
\begin{equation}
    \begin{aligned} I_2(g)&=-\frac{2}{\pi}\int_0^\infty dr\,r^3\int_0^\pi d\theta\,\sin^2\theta\,\mathcal H(re^{i\theta},re^{-i\theta})\\ &=\int_0^\infty dt\,\frac{t e^{-t}}{(1-e^{-t})^2}\left[J_1(2gt)^2-J_2(2gt)^2\right]\,. \end{aligned}
\end{equation}

We use the same contour of integration in both figures \ref{fig:graviton} and \ref{fig:lorentzian}. We show a picture of the integration region at $g=1$ in figure \ref{fig:region}.

\section{Weak and strong coupling expansions}\label{app:expansions}

In this appendix we collect the weak and strong coupling expansions used in figures \ref{fig:pomeroncoupling}, \ref{fig:graviton} and \ref{fig:multipoles}.

\subsection{Pomeron coupling}

At weak coupling
\begin{equation}\label{eq:weakcoupling}
    \beta(\nu)=g^4\beta_2(\nu)+g^6\beta_3(\nu)+O(g^8)\,.
\end{equation}
The leading order is \cite{Cornalba:2008qf,Costa:2012cb}
\begin{equation}
    \beta_2=\frac{8\pi^3\tanh\frac{\pi\nu}{2}}{\nu\cosh^2\frac{\pi\nu}{2}}\,,
\end{equation}
and the NLO is (we note an overall minus sign difference) \cite{Costa:2013zra}
\begin{equation}
    \beta_3=\frac{8\pi^5\big(\sinh\frac{3\pi\nu}{2}-11\sinh\frac{\pi\nu}{2}\big)}{3\nu\cosh^5\frac{\pi\nu}{2}}-\big(\tfrac{j_1^2}{4}+\tfrac{2\pi^2}{3}\big)\beta_2\,,
\end{equation}
where $j_1$ is the leading correction to the BFKL spin, \mbox{$j=1+g^2j_1+\dots$},
\begin{equation}
j_1=8\psi(1)-4\psi\big(\tfrac{1+i\nu}{2}\big)-4\psi\big(\tfrac{1-i\nu}{2}\big)\,,
\end{equation}
with $\psi$ the digamma function.

At strong coupling, we start from the dimension of the leading trajectory \cite{Basso:2011rs,Gromov:2014bva}
\begin{equation}\label{eq:Dstrong}
\begin{aligned}
    \Delta^2&=4+\Big(4+2\sqrt{\lambda}\,\frac{I_3(\sqrt\lambda)}{I_2(\sqrt\lambda)}\Big)S+\Big(\tfrac{3}{2}+\tfrac{3-24\zeta_3}{8\sqrt\lambda}\\
    &-\tfrac{27+72\zeta_3}{16\lambda}-\tfrac{111-6\zeta_3-120\zeta_5}{16\lambda^{3/2}}\Big)S^2\\
    &-\Big(\tfrac{3}{8\sqrt\lambda}+\tfrac{9-60\zeta_3-60\zeta_5}{16\lambda}\Big)S^3+\dots
\end{aligned}
\end{equation}
with $I_n$ the Bessel functions, and from its structure constants \cite{Alday:2023mvu,Basso:2025mca,Ekhammar:2026deo,Ekhammar:2026pxr}
\begin{equation}\label{eq:Cstrong}
\begin{aligned}
    C_{\mathcal O}^2&=\frac{\Gamma(h)^4\,\Gamma(h+2)^2\,\Gamma(2-\bar h)^2}{4\,\Gamma(2h)\Gamma(2h-1)\,\Gamma(1+\frac S2)^2}\,\frac{e^{2f(S)}}{\lambda^{S/2}}\,,\\
    f(S)&=\tfrac{1}{\sqrt\lambda}\Big[\tfrac{5}{8}S-\tfrac{7-4\zeta_3}{16}S^2\Big]-\tfrac{1}{\lambda}\Big[\tfrac{13+24\zeta_3}{32}S\\
    &+\tfrac{49-8\zeta_3}{64}S^2-\tfrac{25-12\zeta_3-12\zeta_5}{64}S^3\Big]\\
    &-\tfrac{1}{\lambda^{3/2}}\Big[\tfrac{29-6\zeta_3}{16}S-\tfrac{131+648\zeta_3+576\zeta_5}{768}S^2\Big]\\
    &-\tfrac{1}{\lambda^2}\,\tfrac{933-420\zeta_3-840\zeta_5}{256}S+\dots
\end{aligned}
\end{equation}
The Pomeron has $S\sim1/\sqrt\lambda$, and we only display the terms that contribute at the order to which we work.

First, we solve $\Delta(S)=i\nu$ for $S$. From (\ref{eq:Dstrong}), order by order,
\begin{equation}\label{eq:Spomeron}
\begin{aligned}
    S&=-\frac{\kappa}{2}\bigg[\frac{1}{\lambda^{1/2}}+\frac{1}{2\lambda}+\frac{3\kappa-13}{8\lambda^{3/2}}\\
    &+\frac{1}{\lambda^{2}}\Big(\tfrac{21-24\zeta_3}{32}\kappa-\tfrac{29}{8}\Big)\\
    &+\frac{1}{\lambda^{5/2}}\Big(\tfrac{21}{64}\kappa^2-\tfrac{117+144\zeta_3}{64}\kappa-\tfrac{97}{128}\Big)+\dots\bigg]
\end{aligned}
\end{equation}
with $\kappa=4+\nu^2$. Next we compute (\ref{eq:pomeronresidue}). We obtain
\begin{equation}\label{eq:pomeronstrong}
\begin{aligned}
    \beta(\nu)&=\frac{\Gamma\big(2+\frac{i\nu}{2}\big)^2\,\Gamma\big(2-\frac{i\nu}{2}\big)^2}{2\sqrt\lambda}\,\exp\bigg[-\Lambda S\\
    &+\frac{2\psi_1-\zeta_2}{4}S^2+\frac{\psi_2+\zeta_3}{12}S^3+\frac{\psi_3-3\zeta_4}{96}S^4\\
    &+\frac{\psi_4+12\zeta_5}{960}S^5+\sum_{k=1}^5\frac{r_k}{\lambda^{k/2}}+O(\lambda^{-3})\bigg]
\end{aligned}
\end{equation}
where $\psi_k=\tfrac12\big[\psi^{(k)}\big(2+\tfrac{i\nu}{2}\big)+\psi^{(k)}\big(2-\tfrac{i\nu}{2}\big)\big]$, $\Lambda=\log\sqrt\lambda-\gamma_E-2\psi_0$, and
\begin{equation}\label{eq:rk}
\begin{aligned}
    r_1&=\frac12\,,\qquad r_2=\frac{\kappa-14}{8}\,,\\[3pt]
    r_3&=\frac{4\zeta_3-7}{32}\kappa^2+\frac{33-24\zeta_3}{32}\kappa-\frac{133}{48}\,,\\[3pt]
    r_4&=\frac{24\zeta_3-17}{128}\kappa^2+\frac{1-30\zeta_3}{8}\kappa-\frac{11}{16}\,,\\[3pt]
    r_5&=\frac{36\zeta_3+12\zeta_5-67}{256}\kappa^3\\[3pt]
    &\quad+\frac{2963-4296\zeta_3-1584\zeta_5}{1536}\kappa^2\\[3pt]
    &\quad+\frac{30\zeta_5-39\zeta_3-344}{64}\kappa+\frac{6983}{1280}\,.
\end{aligned}
\end{equation}

\subsection{Reduced correlator}

At weak coupling
\begin{equation}\label{eq:Hweak}
    \mathcal{H}=\frac{2}{uv}\sum_{L\geq1}g^{2L}F^{(L)}(z,\bar z)\,.
\end{equation}
At one and two loops, the result can be written in terms of the ladder functions
\begin{multline}\label{eq:ladders}
    \Phi_L(z,\bar z)=\sum_{r=0}^L\frac{(-1)^r(2L-r)!}{r!\,(L-r)!\,L!}\log^r(z\bar z)\\
    \times\frac{\text{Li}_{2L-r}(z)-\text{Li}_{2L-r}(\bar z)}{z-\bar z}\,,
\end{multline}
with $\Phi_1=F_1$ in (\ref{eq:sugra}). They are \cite{Gonzalez-Rey:1998wyj,Eden:1998hh,Eden:2000mv,Bianchi:2000hn}
\begin{equation}\label{eq:twoloops}
\begin{aligned}
    F^{(1)}&=-\Phi_1(z,\bar z)\,,\\
    F^{(2)}&=2\,\Phi_2(z,\bar z)+2\,\Phi_2(1-z,1-\bar z)\\
    &+\tfrac{2}{v}\,\Phi_2\big(\tfrac{z}{z-1},\tfrac{\bar z}{\bar z-1}\big)+\tfrac{1+u+v}{2}\,\Phi_1(z,\bar z)^2\,.
\end{aligned}
\end{equation}
The three-loop $F^{(3)}$ is given in terms of single-valued polylogarithms in \cite{Drummond:2013nda}, see \cite{B15note} for a typo,
and the four-loop $F^{(4)}$, which includes elliptic functions, in \cite{He:2026uuv}.
For reference, at the point of figure \ref{fig:graviton},
\begin{multline}
    \tfrac{uv}{2}\,\mathcal{H}=-2.64687\,g^2+53.3699\,g^4\\
    -959.193\,g^6+16307.2\,g^8+O(g^{10})\,.
\end{multline}

At strong coupling \cite{Goncalves:2014ffa,Binder:2019jwn,Chester:2020dja,Alday:2022xwz,Alday:2023mvu,Alday:2026ukh,Ekhammar:2026deo,Ekhammar:2026pxr}
\begin{multline}\label{eq:Hstrong}
    \mathcal{H}-\mathcal{H}_{\rm sugra}=\iint\frac{ds\,dt}{(4\pi i)^2}\,u^{\frac{s}{2}-4}\,v^{\frac{t}{2}-4}\,\Gamma\!\left(4-\tfrac{s}{2}\right)^2\\
    \times\Gamma\!\left(4-\tfrac{t}{2}\right)^2\,\Gamma\!\left(\tfrac{s+t}{2}-4\right)^2\,\sum_{k}\frac{M_k}{\lambda^{k/2}}
\end{multline}
over $\text{Re}\,s=\text{Re}\,t=\tfrac{16}{3}$. In terms of the shifted variables $s_1=s-\tfrac{16}{3}$, $s_2=t-\tfrac{16}{3}$, $s_3=-s_1-s_2$, and
\begin{equation}\label{eq:sigmas}
    \sigma_2=s_1^2+s_2^2+s_3^2\,,\qquad \sigma_3=s_1s_2s_3\,,
\end{equation}
the non-zero coefficients are
\begin{align}
    M_3&=120\,\zeta_3\,,\qquad M_5=210\,\zeta_5\,(7+3\sigma_2)\,,\notag\\
    M_6&=-\tfrac{140}{3}\zeta_3^2\,(320+99\sigma_2-108\sigma_3)\,,\notag\\
    M_7&=\tfrac{35}{16}\zeta_7\,(178909+73638\sigma_2-77328\sigma_3\notag\\
    &\quad+2592\sigma_2^2)\,,\notag\\
    M_8&=-70\,\zeta_3\zeta_5\,(111424+53247\sigma_2-66960\sigma_3\notag\\
    &\quad+2619\sigma_2^2-1620\sigma_2\sigma_3)\,,\notag\\
    M_9&=\zeta_9\big(\tfrac{155925}{2}\sigma_2^3+207900\sigma_3^2-\tfrac{14119875}{2}\sigma_2\sigma_3\notag\\
    &\quad+\tfrac{36027915}{4}\sigma_2^2-\tfrac{360981775}{2}\sigma_3+\tfrac{12702860555}{96}\sigma_2\notag\\
    &\quad+\tfrac{207024885265}{864}\big)+\zeta_3^3\big(415800\sigma_3^2\label{eq:Mk}\\
    &\quad-1197000\sigma_2\sigma_3+1146180\sigma_2^2\notag\\
    &\quad-30637600\sigma_3+\tfrac{58610720}{3}\sigma_2+\tfrac{1009999360}{27}\big)\,,\notag
\end{align}
and
\begin{align}
    M_{10}&=\zeta_3\zeta_7\big(1871100\sigma_2^2\sigma_3-4209975\sigma_2^3\notag\\
    &\quad-\tfrac{117411525}{2}\sigma_3^2+\tfrac{2874477375}{8}\sigma_2\sigma_3\notag\\
    &\quad-\tfrac{5577325425}{16}\sigma_2^2+6670739250\sigma_3\notag\\
    &\quad-\tfrac{69037631775}{16}\sigma_2-\tfrac{21353785100}{3}\big)\label{eq:M10}\\
    &\quad+\zeta_5^2\big(935550\sigma_2^2\sigma_3-\tfrac{4521825}{2}\sigma_2^3\notag\\
    &\quad-17775450\sigma_3^2+\tfrac{321701625}{2}\sigma_2\sigma_3\notag\\
    &\quad-\tfrac{648164475}{4}\sigma_2^2+2881755450\sigma_3\notag\\
    &\quad-\tfrac{7658357175}{4}\sigma_2-\tfrac{9226894000}{3}\big)\,.\notag
\end{align}

\subsection{Multipoles of the energy correlator}

At weak coupling, $\mathrm{EEC}(z)$ is known through four loops \cite{Belitsky:2013ofa,Henn:2019gkr,He:2026uuv}.
Writing $c_\ell=\sum_L c_\ell^{(L)}g^{2L}$, the multipoles follow from
\begin{multline}\label{eq:cweak}
    c_\ell^{(L)}=(2\ell+1)\int_0^1dz\,\mathrm{EEC}^{(L)}(z)\\
    \times\big[P_\ell(1-2z)-(1-z)-(-1)^\ell z\big]
\end{multline}
for $L\geq1$. The last two terms integrate to zero by energy and momentum conservation. We subtract them so that the bracket vanishes at $z=0$ and $z=1$, where $\mathrm{EEC}^{(L)}$ is singular and has contact terms \cite{Korchemsky:2019nzm,Kologlu:2019mfz}.

At $L=0$, $c_\ell^{(0)}=2\ell+1$ for even $\ell$ and $0$ for odd $\ell$. The results are in table (\ref{tab:weakc}).
\begin{center}
\makeatletter\def\@captype{table}\makeatother
\footnotesize
\begin{tabular}{@{}c@{\hspace{.7em}}r@{\hspace{.7em}}r@{\hspace{.7em}}r@{\hspace{.7em}}r@{}}
\hline\hline
\rule{0pt}{2.6ex}%
$\ell$ & $c_\ell^{(1)}$ & $c_\ell^{(2)}$ & $c_\ell^{(3)}$ & $c_\ell^{(4)}$ \\[2pt]
\hline
\rule{0pt}{2.6ex}%
2 & $-9.8696\times10^{1}$ & $1.7525\times10^{3}$ & $-2.9529\times10^{4}$ & $4.8596\times10^{5}$ \\
3 & $4.9709\times10^{1}$ & $-1.6688\times10^{3}$ & $3.9567\times10^{4}$ & $-8.0954\times10^{5}$ \\
4 & $-2.7718\times10^{2}$ & $6.6191\times10^{3}$ & $-1.4007\times10^{5}$ & $2.7562\times10^{6}$ \\
5 & $1.4172\times10^{2}$ & $-5.9703\times10^{3}$ & $1.6765\times10^{5}$ & $-3.9206\times10^{6}$ \\
6 & $-5.0710\times10^{2}$ & $1.4696\times10^{4}$ & $-3.6541\times10^{5}$ & $8.2143\times10^{6}$ \\
7 & $2.6611\times10^{2}$ & $-1.3042\times10^{4}$ & $4.1370\times10^{5}$ & $-1.0708\times10^{7}$ \\
8 & $-7.7612\times10^{2}$ & $2.5888\times10^{4}$ & $-7.2693\times10^{5}$ & $1.8112\times10^{7}$ \\[2pt]
\hline\hline
\end{tabular}
\caption{Weak coupling expansion of the multipoles.}
\label{tab:weakc}
\end{center}

At strong coupling, $\mathrm{EEC}(z)$ is known through order $\lambda^{-3}$ \cite{Hofman:2008ar,Dempsey:2025yiv,Ren:2026zxs,Jackson:2026eml,Ekhammar:2026deo,Ekhammar:2026pxr}.
However, the $k$-th curvature correction to the AdS Virasoro-Shapiro amplitude contributes to $c_\ell$ only from order $\lambda^{-(\ell+k)/2}$ \cite{Ren:2026zxs},
so the four known corrections \cite{Alday:2022xwz,Alday:2023mvu,Alday:2026ukh,Ekhammar:2026deo,Ekhammar:2026pxr}
fix five terms for each $\ell$. We compute them with the method of \cite{Ren:2026zxs},
\begin{equation}\label{eq:cstrong}
    c_\ell=(2\ell+1)\Big(\frac{\lambda_\ell}{\lambda}\Big)^{\ell/2}\bigg[1+\sum_{k=1}^4\frac{a_{\ell,k}}{\lambda^{k/2}}+\dots\bigg]
\end{equation}
with the coefficients in table (\ref{tab:strongc}). The leading term comes from flat space, and is given exactly by \cite{Hofman:2008ar,Dempsey:2025yiv,Ren:2026zxs}
\begin{equation}\label{eq:lambdal}
    (2\ell+1)\,\lambda_\ell^{\ell/2}=\frac{\big[\ell!\,(\ell+2)!\big]^2}{4\,(2\ell)!}\,f_\ell\,,
\end{equation}
where $f_\ell$ is the coefficient of $T^\ell$ in the expansion of $\Gamma(1-2T)/\Gamma(1-T)^2$ at small $T$.
\begin{center}
\makeatletter\def\@captype{table}\makeatother
\footnotesize
\begin{tabular}{@{}c@{\hspace{.7em}}r@{\hspace{.7em}}r@{\hspace{.7em}}r@{\hspace{.7em}}r@{}}
\hline\hline
\rule{0pt}{2.6ex}%
$\ell$ & $a_{\ell,1}$ & $a_{\ell,2}$ & $a_{\ell,3}$ & $a_{\ell,4}$ \\[2pt]
\hline
\rule{0pt}{2.6ex}%
2 & $-2.6538\times10^{0}$ & $1.6471\times10^{1}$ & $-1.5439\times10^{2}$ & $1.7853\times10^{3}$ \\
3 & $-1.5576\times10^{1}$ & $2.2706\times10^{2}$ & $-3.9310\times10^{3}$ & $8.1434\times10^{4}$ \\
4 & $-3.2962\times10^{1}$ & $9.4021\times10^{2}$ & $-2.8141\times10^{4}$ & $9.3354\times10^{5}$ \\
5 & $-6.2096\times10^{1}$ & $2.9927\times10^{3}$ & $-1.4098\times10^{5}$ & $6.9797\times10^{6}$ \\
6 & $-1.0276\times10^{2}$ & $7.6852\times10^{3}$ & $-5.3412\times10^{5}$ & $3.7495\times10^{7}$ \\
7 & $-1.5752\times10^{2}$ & $1.7214\times10^{4}$ & $-1.6829\times10^{6}$ & $1.6113\times10^{8}$ \\
8 & $-2.2827\times10^{2}$ & $3.4851\times10^{4}$ & $-4.6200\times10^{6}$ & $5.8508\times10^{8}$ \\[2pt]
\hline\hline
\end{tabular}
\caption{Strong coupling expansion (\ref{eq:cstrong}) of the multipoles.}
\label{tab:strongc}
\end{center}
For $\ell\geq5$ we replace the square bracket by the Pad\'e approximant
\begin{equation}
    \text{Pad\'e}_{1,3}=\frac{1+p_1\lambda^{-1/2}}{1+q_1\lambda^{-1/2}+q_2\lambda^{-1}+q_3\lambda^{-3/2}}\,,
\end{equation}
with the four coefficients fixed to match (\ref{eq:cstrong}).

\bibliography{refs}

\end{document}